\documentclass[aps,prd,twocolumn,superscriptaddress,nofootinbib]{revtex4-2}
\usepackage[T1]{fontenc}
\usepackage[utf8]{inputenc}
\usepackage{amsmath,amssymb,mathtools,bm}
\usepackage{xcolor}
\usepackage{hyperref}
\hypersetup{hidelinks}
\usepackage{microtype}
\allowdisplaybreaks[1]
\newcommand{\ks}{\mathrm{KS}}
\newcommand{\eff}{\mathrm{eff}}
\newcommand{\phys}{\mathrm{phys}}
\newcommand{\area}{\mathrm{area}}
\newcommand{\dd}{\mathrm{d}}
\newcommand{\ii}{\iota}
\newcommand{\Lie}{\mathcal L}
\newcommand{\cM}{\mathcal M}
\newcommand{\cF}{\mathcal F}
\newcommand{\cK}{\mathcal K}
\begin{document}
\title{Kerr--Schild Gauss law and modified Smarr relation in non-minimal $Y(R)F^2$ gravity}
\author{\"{O}zcan Sert}\email{osert@pau.edu.tr}
\affiliation{Department of Physics, Faculty of Science, Pamukkale University, 20070 Denizli, T\"urkiye}
\begin{abstract}
\begingroup\color{black}
We investigate the Kerr--Schild single-copy Gauss law in four-dimensional non-minimal $Y(R)F^2$ gravity on the selected $\Psi=0$ branch. For static spherically symmetric spacetimes, we derive the geometric Gauss law from the Ricci one-forms and identify an effective source containing electromagnetic and curvature contributions. We verify the field equations for logarithmic and power-law black-hole solutions, including the resonant $\beta=-1/3$ branch. For the asymptotically admissible logarithmic and nonresonant power-law families, covariant surface-charge calculations yield the Hamiltonian mass, electric charge, and Wald entropy. The corresponding first laws and coupling-work coefficients are independently verified through parameter variations and extended Iyer--Wald bulk integrals. We show that the curvature contribution to the integrated geometric Gauss law reproduces the coupling-work term in the extended Smarr relation after the appropriate physical charge normalizations are imposed. This establishes a connection between Kerr--Schild single-copy geometry and black-hole thermodynamics in the selected non-minimal theory, without identifying the geometric flux with a physical conserved charge.
\endgroup
\end{abstract}
\maketitle
\section{Introduction}
The Kerr--Schild formulation describes certain exact gravitational solutions as deformations of a background metric. For geodesic null Kerr--Schild vectors the Einstein equations exhibit a notable linear structure, as shown by G\"urses and G\"ursey~\cite{r1}. This plays an important role in the classical double-copy correspondence between gravitational and gauge-theory configurations~\cite{r2,r3}. Extensions to maximally symmetric backgrounds and perturbatively constructed spacetimes have broadened its scope~\cite{r4,r5}. The correspondence alone, however, does not establish a thermodynamic interpretation of black-hole horizons in terms of the gauge field.

Alka\c{c} showed that the integrated Kerr--Schild single-copy Gauss law reproduces the structure of the Smarr relation for static spherical black holes~\cite{r6}. The latter relates mass, horizon contributions, and other conserved charges~\cite{r7}, while Komar integrals offer a complementary geometrical description~\cite{r8,r9}. In the geometric single copy, a horizon electric flux is related to the difference between the horizon and asymptotic fluxes through an effective source. We extend this source--flux comparison to non-minimal $Y(R)F^2$ gravity while determining its thermodynamic charges independently.

\begingroup\color{black}
To extend the Gauss--Smarr correspondence to non-minimal gravity, we distinguish the geometric Kerr--Schild single-copy field from the physical electromagnetic field. We consider static spherical spacetimes sourced by radial, non-null Abelian electromagnetic fields, with the geometric single-copy potential $A^{\ks}_\mu=\phi k_\mu$ associated with $g_{\mu\nu}=\eta_{\mu\nu}+\phi k_\mu k_\nu$. This potential is not, by definition, the physical electromagnetic potential. Our setting differs from the related non-Abelian plane-wave correspondence on Kerr--Schild--Kundt backgrounds~\cite{r10} and from the curvature-level double-copy identity for a special Einstein--Yang--Mills plane-wave family~\cite{r11}; no factorization of the full Riemann tensor is assumed here.
\endgroup

\begingroup\color{black}
Curvature-dependent electromagnetic couplings make the distinction between geometric and physical fields particularly important. Non-minimal electromagnetic interactions have been studied in several gravitational settings~\cite{r12,r13,r14}, including magnetic monopoles~\cite{r15}, regular black holes~\cite{r16}, and stellar configurations~\cite{r17,r18}. Black-hole thermodynamics and modified Smarr relations in $Y(R)F^2$ gravity have also been investigated~\cite{r19}. Accordingly, our aim is not to introduce a curvature-modified Smarr relation, but to extend the Kerr--Schild Gauss--Smarr comparison of Ref.~\cite{r6} to the selected non-minimal theory.

In this setting, the physical electromagnetic displacement satisfies a conserved-flux law, whereas the geometric Kerr--Schild field has an effective source determined by the gravitational equations. We derive this source explicitly and compare the integrated geometric identity with independently normalized thermodynamic charges. The source identity is an on-shell reformulation of the radial gravitational equation; the additional contribution is its constitutive dependence and its relation to the curvature-coupling work term.

To establish this relation, we determine the Hamiltonian mass, electric charge, and Wald entropy using covariant surface variations rather than identifying geometric fluxes with conserved physical charges. The covariant phase-space framework~\cite{r21}, its extension to variable couplings~\cite{r22}, and the possible effects of non-minimal horizon terms~\cite{r23} provide the appropriate setting. Related modifications of first-law and Smarr relations in nonlinear gauge theories were discussed in Ref.~\cite{r20}. We then compare the independently derived coupling-work terms with the integrated Kerr--Schild Gauss law under the boundary conditions specified below.
\endgroup

We work on the consistent $\Psi=0$ branch identified through the trace of the unrestricted field equations. The associated composite scalar is constant on this branch, removing its derivative terms from the reduced equations but not establishing ghost freedom or stability away from it. For static spherical geometries we derive the local single-copy Gauss law from a mixed Ricci component and verify the independent reduced gravitational equations for logarithmic, power-law, and resonant $\beta=-1/3$ solutions. The resonant asymptotic divergence requires separate boundary treatment.

\begingroup\color{black}
For the asymptotically flat logarithmic and admissible generic power-law families, we therefore compute gravitational and electromagnetic covariant surface charges in a common normalization and verify the fixed-coupling first laws, accounting for the dependence of the reference scale on the electric parameter and curvature coupling. For each family, the $R_0$ work term is evaluated both by parameter differentiation and by an extended Iyer--Wald bulk integral, with $\lambda$ or $\beta$ held fixed, respectively. We then compare the resulting scaling Smarr relation with the integrated geometrical Gauss law. This geometric interpretation is complementary to earlier work on Killing forms and related Kerr--Schild double copies~\cite{r24}. The following sections establish the relevant equations, solution families, and limits of the comparison.
\endgroup

\section{Non-minimal $Y(R)F^2$ gravity}
A natural extension of Einstein--Maxwell theory introduces a curvature-dependent electromagnetic coupling $Y(R)$, modifying both electromagnetic response and gravitational field equations. Such interactions have been studied in primordial magnetogenesis~\cite{r25,r26,r27}. Power-law and logarithmic choices admit exact static spherical solutions~\cite{r28,r29}; an extension with scalar field and anisotropic matter was considered in Ref.~\cite{r30}. Here we restrict to the scalar-free, matter-free sector and independently verify its equations. We use an orthonormal coframe $e^a$ in four spacetime dimensions, with torsion constrained by a multiplier. The action is
\begin{equation}\label{eq:action}
 I=\int\left[\frac{R}{2\kappa^2}*1-Y(R)F\wedge *F+\lambda_a\wedge T^a\right].
\end{equation}
\begingroup
\color{black}
Here $R$ is the Ricci scalar and $Y(R)$ is the non-minimal
curvature-dependent electromagnetic coupling. We write the electromagnetic
field-strength two-form in terms of the Abelian gauge potential one-form $A$ as
\begin{equation}\label{eq:Fdef}
 F=\dd A.
\end{equation}
The coframe one-forms $e^a$ define the metric
$g=\eta_{ab}e^a\otimes e^b$, with
$\eta_{ab}=\operatorname{diag}(-1,1,1,1)$; $*$ denotes the Hodge dual
and $*1$ the spacetime volume four-form. The gravitational coupling is
$\kappa^2=8\pi G$ (in units $c=1$). The torsion two-form is
$T^a=\dd e^a+\omega^a{}_b\wedge e^b$, where $\omega^a{}_b$ is the
Lorentz connection; the multiplier two-form $\lambda_a$ imposes
$T^a=0$. Latin indices refer to orthonormal-frame components, and
$\wedge$ is the exterior product.
We denote interior multiplication by a vector field $X$ as $\iota_X$; for the frame vectors $E_a$ dual to $e^a$, we abbreviate $\iota_a\equiv\iota_{E_a}$, so that $\iota_a e^b=\delta_a^b$.
\endgroup
Independent variations of the coframe, connection, electromagnetic potential, and Lagrange multiplier, followed by elimination of the torsion multiplier, give the unrestricted gravitational equation
\begin{align}\label{eq:full}
0={}&\frac{1}{2\kappa^2}R^{bc}\wedge *e_{abc}+Y(R)\tau_a\nonumber\\
&+2Y_R(\ii_a R^b)\ii_b(F\wedge *F)\nonumber\\
&+D\left[\ii_b\dd\big(Y_RF_{mn}F^{mn}\big)\right]\wedge *e_a{}^b.
\end{align}
Here $D$ is the torsion-free covariant exterior derivative and the electromagnetic energy-momentum three-form is
\begin{equation}\label{eq:tau}
\tau_a=(\ii_aF)\wedge *F-F\wedge\ii_a*F.
\end{equation}
Set
\begin{equation}\label{eq:defX}
\cF\equiv F_{mn}F^{mn},\quad X\equiv Y_R\cF,\quad Y_R\equiv\frac{\dd Y}{\dd R}.
\end{equation}
Using $F\wedge *F=\frac12\cF*1$, the curvature-coupling term becomes
\begin{equation}\label{eq:RicciX}
2Y_R(\ii_aR^b)\ii_b(F\wedge *F)=X*R_a,\quad R_a=\ii_bR^b{}_a.
\end{equation}
Consequently,
\begin{align}\label{eq:compact}
-\frac{1}{2\kappa^2}R^{bc}\wedge *e_{abc}={}&Y\tau_a+X*R_a\nonumber\\
&+D(\ii_b\dd X)\wedge *e_a{}^b.
\end{align}
No condition on $X$ has been imposed. The derivative term has the component representation
\begin{equation}\label{eq:DX}
D(\ii_b\dd X)\wedge *e^{ab}=
\left[(\Box X)\delta^a{}_b-\nabla^a\nabla_bX\right]*e^b,
\end{equation}
where $\Box=\nabla_\mu\nabla^\mu$.

\subsection{Trace equation and the vanishing-$\Psi$ branch}
Taking the coframe trace of Eq.~\eqref{eq:compact} and using the tracelessness of the electromagnetic energy--momentum tensor, we obtain
\begin{equation}\label{eq:trace}
R\left(\kappa^{-2}+X\right)+3\Box X=0.
\end{equation}
To simplify the trace equation, we introduce the composite scalar
\begin{equation}\label{eq:Psi}
\Psi\equiv\kappa^{-2}+Y_RF_{\mu\nu}F^{\mu\nu}.
\end{equation}
The trace equation then reduces to
\begin{equation}\label{eq:PsiEq}
\Box\Psi+\frac{R}{3}\Psi=0.
\end{equation}
The homogeneous trace equation admits the consistent branch $\Psi=0$, but does not require arbitrary solutions of the unrestricted theory to lie on it. The quantity $\Psi$ is composite rather than an independently introduced scalar. On this branch $X=-\kappa^{-2}$ and the $X$-derivative terms vanish in the background field equations. When taking parametric variations within the displayed exact solution family we also require $\delta\Psi=0$ (and thus $\delta X=0$ at fixed $\kappa$). Neither the background restriction nor this tangent-variation condition eliminates general off-branch perturbations or proves kinetic or gradient stability.

We select
\begin{equation}\label{eq:branch}
Y_RF_{\mu\nu}F^{\mu\nu}=-\kappa^{-2},
\end{equation}
which for a purely electric field, $F_{\mu\nu}F^{\mu\nu}=-2E^2$, gives
\begin{equation}\label{eq:branchE}
Y_RE^2=\frac{1}{2\kappa^2}.
\end{equation}

On the selected branch, the coframe equation reduces to
\begin{equation}\label{eq:reduced}
-\frac{1}{2\kappa^2}R^{bc}\wedge *e_{abc}=Y\tau_a-\kappa^{-2}*R_a.
\end{equation}
Using the four-dimensional trace decomposition of the reduced coframe equation, we obtain directly
\begin{equation}\label{eq:RicciComp}
R^a=\frac{\kappa^2}{2}Y*\tau^a+\frac{R}{4}e^a.
\end{equation}
Using the frame expansions
\begin{equation}\label{eq:expansions}
R^a=R^a{}_{,b}e^b,\qquad \tau^a=\tau^a{}_{,b}*e^b,
\end{equation}
one obtains
\begin{equation}\label{eq:mixedField}
R^a{}_{,b}=\frac{\kappa^2}{2}Y\tau^a{}_{,b}+\frac{R}{4}\delta^a{}_b.
\end{equation}
The multiplier enforces the torsion-free constraint
\begin{equation}\label{eq:torsion}T^a=0.\end{equation}
Thus the connection is Levi--Civita. We impose the branch on solutions of the original action, not by augmenting the action with an additional scalar multiplier. Variation of $A$ yields
\begin{equation}\label{eq:maxwell}
\dd(Y*F)=0,\qquad \dd F=0.
\end{equation}
The first relation describes conserved electromagnetic excitation; the second is the Bianchi identity. In the constitutive language of Refs.~\cite{r31,r32}, $Y(R)$ determines the excitation associated with $F$. Its conserved displacement flux is distinct from the flat-background single-copy flux below.
\section{Kerr--Schild coframe and curvature}
In the flat Cartesian background let
\begin{equation}\label{eq:coframe}
e^a=\bar e^a+\frac{\phi}{2}k^ak,\qquad \bar e^a=\delta^a{}_\mu\dd x^\mu,
\end{equation}
with $k=k_a e^a=k_a\bar e^a$ and $k_a k^a=0$. The background null covector is constant in the present sections. The full-frame dual vectors are $E_a=\delta_a{}^\mu\partial_\mu-\frac\phi2 k_a k^\mu\partial_\mu$, and $\partial_a\equiv E_a$ denotes a frame derivative rather than a coordinate derivative. For signature $(-+++)$ an example is $k_a=(1,1,0,0)$, $k^a=(-1,1,0,0)$. Since $\dd k=\dd k^a=0$,
\begin{equation}\label{eq:de}
\dd e^a=\dd\left(\bar e^a+\frac\phi2k^ak\right)=\frac12k^a\dd\phi\wedge k.
\end{equation}

\textcolor{black}{The torsion-free connection one-forms are obtained from the orthonormal coframe through Cartan\'s first structure equation,}
which reads
\begin{equation}\label{eq:Cartan1}
\dd e^a+\omega^a{}_b\wedge e^b=0.
\end{equation}
\textcolor{black}{Substituting Eq.~\eqref{eq:de} into the torsion-free structure equation, using $\iota_a k=k_a$, and defining $P_a\equiv\iota_a d\phi=E_a(\phi)$, we obtain the connection one-forms:}
\begin{equation}\label{eq:spinKS}
\omega_{ab}=\frac12(k_aP_b-k_bP_a)k.
\end{equation}
The derivatives $P_a$ are full-frame derivatives throughout.

\textcolor{black}{We next construct the curvature two-forms from these connection one-forms and contract them to obtain the Ricci one-forms.}
For constant Cartesian $k_a$, each connection one-form is proportional to $k$, so $\omega^a{}_c\wedge\omega^c{}_b=0$. Since
\begin{equation}\label{eq:dP}
\dd P_b=(\partial_c\partial_b\phi)e^c,
\end{equation}
the curvature two-form is
\begin{equation}\label{eq:R2form}
R_{ab}=\frac12\left(k_a\partial_c\partial_b\phi-k_b\partial_c\partial_a\phi\right)e^c\wedge k.
\end{equation}
Contracting gives
\begin{align}\label{eq:Ricci1}
R_b=\frac12\Big[&\big(k^c\partial_c\partial_b\phi-k_b\partial^a\partial_a\phi\big)k\nonumber\\
&+k_bk^a(\partial_c\partial_a\phi)e^c\Big],
\end{align}
and the frame components $R_{b,m}=\ii_mR_b$ read
\begin{align}\label{eq:RicciFrame}
R_{b,m}=\frac12\Big[&k_mk^c\partial_c\partial_b\phi+k_bk^a\partial_m\partial_a\phi\nonumber\\
&-k_mk_b\partial^a\partial_a\phi\Big].
\end{align}
\begingroup\color{black}
Equation~\eqref{eq:RicciFrame} gives the orthonormal-frame representation, for a constant Cartesian null covector, of the standard Kerr--Schild Ricci identity presented in Eq.~(2.6) of Alka\c{c}~\cite{r6}, following the general Kerr--Schild curvature formalism of Stephani et al.~\cite{r39}. This geometric identity is independent of the gravitational field equations. In the next section, we consider the position-dependent radial null congruence and derive the corresponding geometric Gauss law directly from the Ricci one-forms of the static spherical geometry.
\endgroup

\section{Static spherical geometry and Kerr--Schild field}
\begingroup\color{black}
We now consider static, spherically symmetric spacetimes to establish a direct connection between the gravitational field equations of non-minimal $Y(R)F^2$ gravity and the Kerr--Schild single-copy description. We first calculate the Ricci tensor and scalar curvature in terms of the radial metric function $f(r)$. We then express the same metric in Kerr--Schild form and identify the associated vector field on a flat background. This provides the geometric Gauss law whose effective source can be determined from the gravitational field equations in terms of the physical electromagnetic field and spacetime curvature~\cite{r2,r3,r6}.
\endgroup
\textcolor{black}{For the radial analysis, we use the static, spherically symmetric line element}
\begin{equation}\label{eq:metric}
\dd s^2=-f(r)\dd t^2+\frac{\dd r^2}{f(r)}+r^2(\dd\theta^2+\sin^2\theta\dd\varphi^2).
\end{equation}
\textcolor{black}{The corresponding orthonormal coframe, used to evaluate the curvature, is}
\begin{equation}\label{eq:tetrad}
e^0=\sqrt f\dd t,\quad e^1=\frac{\dd r}{\sqrt f},\quad e^2=r\dd\theta,\quad e^3=r\sin\theta\dd\varphi.
\end{equation}
The torsion-free Cartan equation determines the following nonvanishing connection one-forms, up to metric-compatible index symmetry:
\begin{align}\label{eq:connections1}
\omega^0{}_1&=\frac{f'}{2\sqrt f}e^0,&
\omega^2{}_1&=\frac{\sqrt f}{r}e^2,\nonumber\\
\omega^3{}_1&=\frac{\sqrt f}{r}e^3,&
\omega^3{}_2&=\frac{\cot\theta}{r}e^3.
\end{align}
Using these connections to construct the curvature two-forms and contract them gives the Ricci one-forms directly in terms of $f(r)$:
\begin{equation}\label{eq:RicciStatic01}
R_0=\left(\frac{f''}2+\frac{f'}r\right)e^0,\quad
R_1=-\left(\frac{f''}2+\frac{f'}r\right)e^1,
\end{equation}
\begin{equation}\label{eq:RicciStatic23}
R_2=\left(-\frac{f'}r+\frac{1-f}{r^2}\right)e^2,\quad
R_3=\left(-\frac{f'}r+\frac{1-f}{r^2}\right)e^3.
\end{equation}
Contracting these expressions yields the Ricci scalar, which will enter the curvature-dependent electromagnetic coupling and the source of the geometric Gauss law:
\begin{equation}\label{eq:Rscalar}
R=-f''-\frac{4f'}r+\frac{2(1-f)}{r^2}.
\end{equation}
Restricting to the purely electric sector,
\begin{equation}\label{eq:electricF}
F=E_{\phys}(r)e^1\wedge e^0,
\end{equation}
the Maxwell equation
\begin{equation}\label{eq:maxwellRadial}
\dd\big(Y(R)*F\big)=0
\end{equation}
integrates to
\begin{equation}\label{eq:YE}
Y(R)E_{\phys}(r)=\frac{q_e}{r^2}.
\end{equation}
Here $q_e$ determines the conserved physical displacement flux. Curved-background double copies can distinguish background-curvature and matter contributions~\cite{r33}. Our single copy instead uses a flat background, whereas $Y(R)$ changes the electromagnetic constitutive response of the curved solution.

With the background Minkowski time $v$,
\begin{equation}\label{eq:Minkowski}
\eta=-\dd v^2+\dd r^2+r^2(\dd\theta^2+\sin^2\theta\dd\varphi^2),
\end{equation}
set
\begin{equation}\label{eq:KSdefinitions}
\phi(r)=1-f(r),\qquad k=\dd v+\dd r.
\end{equation}
Then
\begin{equation}\label{eq:KSmetric}
g=\eta+\phi k\otimes k.
\end{equation}
The null condition is
\begin{equation}\label{eq:null}
\eta^{\mu\nu}k_\mu k_\nu=-1+1=0.
\end{equation}
The single-copy gauge potential and field strength are
\begin{equation}\label{eq:AKS}
A_{\ks}=\phi(r)k,
\end{equation}
\begin{equation}\label{eq:FKS}
F_{\ks}=\dd A_{\ks}=\dd\phi\wedge k=f'(r)\dd v\wedge\dd r.
\end{equation}
Thus (with this orientation)
\begin{equation}\label{eq:EKS}
E_{\ks}(r)=f'(r).
\end{equation}
Unlike the physical field, $E_{\ks}$ is fixed by the metric.
\subsection{Radial null congruence and geometric Gauss law}
\begingroup
The radial geometrical Gauss law follows directly from the Ricci
one-form $R_0$ in Eq.~\eqref{eq:RicciStatic01}; no separate
Cartesian-coordinate calculation is required. With
$E_{\ks}=f'(r)$, its timelike contraction gives
\begin{align}\label{eq:GaussGeom}
2\ii_0 R_0
&= f''+\frac{2f'}{r}\nonumber\\
&=\frac{1}{r^2}\frac{\dd}{\dd r}\bigl(r^2 E_{\ks}\bigr).
\end{align}
The reduced coframe equation~\eqref{eq:RicciComp} supplies
an independent dynamical relation,
\begin{align}\label{eq:GaussDynamics}
2\ii_0 R_0
&=\kappa^2Y(R)\,\ii_0(*\tau_0)-\frac{R}{2}\nonumber\\
&=\kappa^2Y(R)E_{\phys}^2-\frac{R}{2}.
\end{align}
\endgroup
Combining the two gives
\begin{equation}\label{eq:GaussMain}
\frac1{r^2}\frac{\dd}{\dd r}\big[r^2E_{\ks}(r)\big]
=\kappa^2Y(R)E_{\phys}^2(r)-\frac R2,
\end{equation}
with the effective geometrical source
\begin{equation}\label{eq:rhoKS}
\rho_{\ks}^{\eff}(r)\equiv \kappa^2Y(R)E_{\phys}^2(r)-\frac R2.
\end{equation}
The effective source is determined by the gravitational equations; it is not the physical Maxwell charge density.
\begingroup\color{black}
\subsubsection*{Komar interpretation}
The stationary Killing field gives a geometric interpretation of the
single-copy Gauss law~\cite{r8,r9,r24}. For $\xi=\partial_t$,
$\xi^\flat=-f(r)\dd t$, so the unnormalized Komar two-form is
\endgroup
\begingroup\color{black}
\begin{equation}\label{eq:KomarField}
\cK:=\dd\xi^\flat=f'(r)\dd t\wedge\dd r=F_{\ks}.
\end{equation}
\endgroup
\begingroup\color{black}
The Killing identity then reads
\endgroup
\begingroup\color{black}
\begin{equation}\label{eq:KomarIdentity}
\dd *\cK=2*(\xi^aR_a).
\end{equation}
\endgroup
\begingroup\color{black}
This is the geometric interpretation of Eq.~\eqref{eq:GaussMain},
not an independent calculation of thermodynamic charges, whose
normalization is determined by the covariant surface-charge method
in Sec.~VII.
\endgroup

\section{Logarithmic model}
Motivated by the logarithmic magnetic coupling of Ref.~\cite{r29}, also used in the extended model~\cite{r30}, we adopt the inverse constitutive function in the electric sector,
\begin{equation}\label{eq:Ylog}
Y(R)=\frac1{1-\lambda\ln(R/R_0)},
\end{equation}
with theory parameters $\lambda$ and $R_0$. Since
\begin{equation}\label{eq:YlogR}
Y_R=\frac{\lambda Y^2}{R},
\end{equation}
Eqs.~\eqref{eq:YE} and \eqref{eq:branchE} imply
\begin{equation}\label{eq:logR}
R(r)=\frac{2\lambda\kappa^2q_e^2}{r^4}.
\end{equation}
Define the reference length $r_0$ by
\begin{equation}\label{eq:logr0}
R_0=\frac{2\lambda\kappa^2q_e^2}{r_0^4}.
\end{equation}
At fixed $\lambda,R_0$, therefore,
\begin{equation}\label{eq:dr0}
\frac{\dd r_0}{r_0}=\frac12\frac{\dd q_e}{q_e}.
\end{equation}
The coupling and physical electric field become
\begin{equation}\label{eq:Ylogr}
Y(r)=\frac1{1+4\lambda\ln(r/r_0)},
\end{equation}
\begin{equation}\label{eq:Elog}
E_{\phys}(r)=\frac{q_e}{r^2}\left[1+4\lambda\ln\left(\frac r{r_0}\right)\right].
\end{equation}
\begingroup\color{black}
Substituting the curvature profile and the physical electric field into the geometric Gauss law, we integrate the resulting radial equation. Fixing the asymptotic normalization $f(r)\to1$, we obtain the metric function
\endgroup
\begin{align}\label{eq:flog}
f(r)=1-\frac{2M}{r}+\frac{\kappa^2q_e^2}{2r^2}
\left[1+5\lambda+4\lambda\ln\left(\frac r{r_0}\right)\right].
\end{align}
$M$ denotes the coefficient of the $1/r$ term; its Hamiltonian normalization is determined below. The geometrical electric field is
\begin{align}\label{eq:EKSlog}
E_{\ks}=\frac{2M}{r^2}-\frac{\kappa^2q_e^2}{r^3}
\left[1+3\lambda+4\lambda\ln\left(\frac r{r_0}\right)\right],
\end{align}
and its divergence is
\begin{equation}\label{eq:rhoLog}
\rho_{\ks}^{\eff}(r)=\frac{\kappa^2q_e^2}{r^4}
\left[1-\lambda+4\lambda\ln\left(\frac r{r_0}\right)\right].
\end{equation}
These expressions explicitly satisfy Eq.~\eqref{eq:GaussMain}. As an independent check of the angular gravitational equation, the metric yields
\begin{align}\label{eq:angularLog}
\iota_2 R_2&=-\frac{f'}r+\frac{1-f}{r^2}\nonumber\\
&=\frac{\kappa^2q_e^2}{2r^4}\left[1+\lambda+4\lambda\ln\left(\frac r{r_0}\right)\right]\nonumber\\
&=\frac{\kappa^2Y(R)E_{\phys}^2}{2}+\frac R4.
\end{align}
Thus the logarithmic solution satisfies both independent reduced gravitational equations.

\subsection{Physical exterior domain and a regular-horizon example}
The logarithmic coupling is real when $R/R_0>0$, so nonzero $q_e$ requires $\lambda/R_0>0$. The constitutive coupling and its pole are
\begin{equation}\label{eq:pole}
Y(r)=\frac1{1+4\lambda\ln(r/r_0)},\quad
r_p=r_0\exp\left(-\frac1{4\lambda}\right).
\end{equation}
For $\lambda>0$ and $R_0>0$, $Y$ is positive, finite, and nonzero on any exterior $r\ge r_+>r_p$. The electric field and curvature are finite at a regular horizon, while $Y\to0^+$ at infinity. For $\lambda<0$, $Y$ is positive inside $r_p$ and negative outside; thus no complete exterior extending to infinity has an everywhere positive and finite constitutive coupling. Positivity is necessary for the usual electromagnetic kinetic sign, but does not prove stability of the coupled system.

A nonextremal outer horizon in the positive domain satisfies
\begin{equation}\label{eq:horizonRequirement}
f(r_+)=0,\quad r_+>r_p,\quad T_H=\frac{f'(r_+)}{4\pi}>0.
\end{equation}
Since $f\to1$ at infinity, $f(r_p^+)<0$ is a sufficient root-existence criterion for $\lambda>0$, equivalent to
\begin{equation}\label{eq:rootCondition}
M>\frac{r_p}{2}+\frac{5\lambda\kappa^2q_e^2}{4r_p}.
\end{equation}
For illustration, take $G=1$, $M=r_0=1$, $\lambda=0.1$ and $\kappa^2q_e^2/2=0.25$, implying $R_0=0.1$. Then $r_p\simeq0.082085$, the exterior root is $r_+\simeq1.754188$, $Y(r_+)\simeq0.81646$ and $T_H\simeq0.04048$. This exhibits a regular positive-$Y$ exterior but is not a global horizon classification.

Finally, $Y_RE_{\phys}^2=1/(2\kappa^2)$ requires $q_e\ne0$ and $\lambda\ne0$. At $\lambda=0$, $Y_R=0$, inconsistent with the selected branch. Thus its minimally coupled Einstein--Maxwell limit is not smooth, and neither the Wald entropy nor the Hamiltonian charge normalization should be inferred by setting $\lambda=0$ in the metric alone.

\section{Power-law coupling and its resonant branch}
Following electric--magnetic duality in non-minimal $Y(R)$ electrodynamics~\cite{r34}, we take the inverse of the magnetic power-law coupling of Refs.~\cite{r28,r30}:
\begin{equation}\label{eq:Ypower}
Y(R)=\frac1{1-R_0R^\beta},\qquad
Y_R=\frac{\beta R_0R^{\beta-1}}{(1-R_0R^\beta)^2}.
\end{equation}
The parameter $R_0$ here is a coupling constant, not the reference curvature of the preceding logarithmic model. We restrict to a real branch on which $Y$ is finite and nonzero. This electromagnetic duality acts on the physical Maxwell sector and must not be confused with the Kerr--Schild single copy.

\subsection{Generic power-law solutions}
The physical Maxwell relation and the $\Psi=0$ branch give
\begin{equation}\label{eq:powerRcond}
\beta R_0R^{\beta-1}=\frac{r^4}{2\kappa^2q_e^2}.
\end{equation}
For $\beta\ne0,1$ define
\begin{equation}\label{eq:alpha}
C_\beta=\left(\frac1{2\kappa^2\beta R_0q_e^2}\right)^{\!1/(\beta-1)},\quad
\alpha=\frac{2(\beta+1)}{\beta-1}.
\end{equation}
Then
\begin{equation}\label{eq:powerFields}
R(r)=C_\beta r^{\alpha-2},\quad
E_{\phys}(r)=\frac{q_e}{r^2}\left[1-R_0C_\beta^\beta r^{\alpha+2}\right].
\end{equation}
The effective single-copy source is
\begin{equation}\label{eq:powerSource}
\rho_{\ks}^{\eff}=\frac{\kappa^2q_e^2}{r^4}
-\frac{\beta+1}{2\beta}C_\beta r^{\alpha-2}.
\end{equation}
For $\beta\ne-1/3$, integrating the geometrical Gauss law yields
\begin{equation}\label{eq:powerMetric}
f(r)=1-\frac{2M}{r}+\frac{\kappa^2q_e^2}{2r^2}-a_\beta r^\alpha,\quad
a_\beta=\frac{C_\beta}{(\alpha+1)(\alpha+2)}.
\end{equation}
$M$ remains a metric integration parameter; a thermodynamic Hamiltonian mass would require separate boundary analysis. The single-copy field and flux are
\begin{equation}\label{eq:powerKS}
E_{\ks}=\frac{2M}{r^2}-\frac{\kappa^2q_e^2}{r^3}-a_\beta\alpha r^{\alpha-1},
\end{equation}
\begin{equation}\label{eq:powerFlux}
\frac{r^2E_{\ks}}2=M-\frac{\kappa^2q_e^2}{2r}
-\frac{a_\beta\alpha}{2}r^{\alpha+1}.
\end{equation}
The scalar-curvature identity gives $R=C_\beta r^{\alpha-2}$, and differentiation verifies
\begin{align}\label{eq:powerGauss}
\frac1{r^2}\frac{\dd}{\dd r}(r^2E_{\ks})
&=\frac{\kappa^2q_e^2}{r^4}-a_\beta\alpha(\alpha+1)r^{\alpha-2}\nonumber\\
&=\rho_{\ks}^{\eff}.
\end{align}

\subsection{Real, positive-coupling exterior and minimal-coupling limit}
\begingroup
For the asymptotically admissible nonresonant interval $-1/3<\beta<1$ ($\beta\ne0$), consider the real branch $C_\beta>0$, $q_e\ne0$ and $R(r)>0$. Equation~\eqref{eq:powerRcond} then requires $\beta R_0>0$. Introducing
\begin{align}\label{eq:powerConstitutiveDomain}
 z_\beta(r)=R_0 C_\beta^\beta r^{\alpha+2},\nonumber\\
 Y(r)=\frac{1}{1-z_\beta(r)},\qquad
 \alpha+2=\frac{4\beta}{\beta-1}.
\end{align}
shows that the positive-coupling domains differ on the two sides of $\beta=0$. For $-1/3<\beta<0$, one has $R_0<0$, $z_\beta<0$, and therefore $0<Y<1$ at every finite $r>0$; however $Y\to0^+$ as $r\to\infty$, so positivity alone does not establish a uniformly weakly coupled electromagnetic sector. For $0<\beta<1$, $R_0>0$ and $z_\beta>0$ decreases with $r$. In this case $Y>0$ on the complete black-hole exterior only if the outer horizon lies strictly beyond the constitutive pole,
\begin{equation}\label{eq:powerPoleRadius}
 r_+>r_{p,\beta},\qquad
 r_{p,\beta}=(R_0 C_\beta^\beta)^{-1/(\alpha+2)},
\end{equation}
where $z_\beta(r_{p,\beta})=1$. Then $Y\to1$ at infinity. These statements are conditional on the existence of a regular outer horizon; the inequality alone does not establish a global horizon classification or dynamical stability. Moreover, the selected constraint $Y_R E_{\phys}^{2}=1/(2\kappa^2)$ excludes $Y_R=0$ when the electric field is finite. Consequently, the formal limit $R_0\to0$ at fixed $\beta$ cannot be taken as a smooth minimally coupled Einstein--Maxwell limit within this branch, just as the $\lambda\to0$ limit cannot be taken in the logarithmic family.
\endgroup

\begingroup
\subsection{Existence of regular positive-coupling black-hole exteriors}
The positivity of the non-minimal coupling $Y(R)$ and the existence
of a regular event horizon impose distinct conditions on the
solutions. We now show that these conditions can be satisfied
simultaneously for both negative and positive values of $\beta$.

To demonstrate this, consider $\beta=-1/4$ and $\beta=1/2$, with
$G=1$, $q_e=1$, $C_\beta=1$, and $r_+=10$. The coupling parameter
$R_0$ follows from Eq.~\eqref{eq:alpha}, whereas $f(r_+)=0$
determines the mass parameter,
\begin{equation}\label{eq:powerNumericalMass}
M=\frac{r_+}{2}\left(1+\frac{\kappa^2q_e^2}{2r_+^2}
-a_\beta r_+^\alpha\right).
\end{equation}
\begingroup\color{black}
For both representative choices $\beta=-1/4$ and $\beta=1/2$, the coupling $Y(r)$ remains positive and finite throughout the exterior. Moreover, $f(r_+)=0$ and $f'(r)>0$ for $r\ge r_+$, so $f(r)>0$ outside the horizon and $r_+=10$ is the outermost nonextremal horizon in each case. These examples establish the existence of admissible black-hole exteriors for both signs of $\beta$, without implying dynamical stability.
\endgroup

\subsection{Positive coupling and perturbative stability}
The black-hole solutions considered above satisfy $Y(R)>0$
throughout their exterior regions. This ensures the
conventional sign of the electromagnetic kinetic term
when the background metric is held fixed. Consider a small
perturbation $a$ of the electromagnetic potential one-form,
$A\to A+a$, so that $\delta F=\dd a$. The quadratic
electromagnetic action at fixed metric is
\begin{equation}\label{eq:fixedMetricQuadraticMaxwell}
I_A^{(2)}\big|_{\delta g=0}
=-\int Y(R_{\mathrm{bg}})\,\dd a\wedge *\dd a.
\end{equation}
Here $R_{\mathrm{bg}}$ is the scalar curvature of the
background solution, and the Hodge dual is taken with
its metric. Thus $Y(R_{\mathrm{bg}})>0$ gives the standard
sign of the Maxwell kinetic term.

However, this condition alone does not establish the
dynamical stability of the black hole. In non-minimal
$Y(R)F^2$ gravity, electromagnetic and gravitational
perturbations are coupled through the curvature dependence
of $Y(R)$. A complete stability analysis requires the
quadratic action of the coupled system, including its
constraints and propagating degrees of freedom.

The asymptotic behavior of the coupling also differs
among the solution families. In the logarithmic model
with $\lambda>0$ and the power-law family with
$-1/3<\beta<0$, one has $Y(r)\to0^+$ as $r\to\infty$;
for $0<\beta<1$, $Y(r)\to1$. Although $Y(R)>0$ at each
finite exterior radius in the admissible examples, the
vanishing asymptotic limit in the first two families
requires further investigation of perturbative and
boundary behavior.

Consequently, these solutions establish regular exteriors
with a positive electromagnetic kinetic coefficient, but
do not constitute a proof of dynamical stability.
\endgroup

\subsection{The resonant exponent $\beta=-1/3$}
For $\beta=-1/3$, $\alpha=-1$, and the denominator $\alpha+1$ of Eq.~\eqref{eq:powerMetric} vanishes. One must integrate the radial equation at this exponent rather than substitute into the generic coefficient. Define $C_*=C_{-1/3}$, with
\begin{equation}\label{eq:resonantR}
C_*=\left(-\frac3{2\kappa^2R_0q_e^2}\right)^{-3/4},\quad R(r)=\frac{C_*}{r^3},
\end{equation}
subject to the reality of the fractional power. Then
\begin{equation}\label{eq:resonantE}
E_{\phys}(r)=\frac{q_e}{r^2}\left(1-R_0C_*^{-1/3}r\right),
\end{equation}
and
\begin{equation}\label{eq:resonantSource}
\rho_{\ks}^{\eff}(r)=\frac{\kappa^2q_e^2}{r^4}+\frac{C_*}{r^3}.
\end{equation}
Integrating $(r^2f')'=r^2\rho_{\ks}^{\eff}$ with the asymptotic constant in $f$ normalized to unity yields
\begin{equation}\label{eq:resonantMetric}
f(r)=1-\frac{2M_*}{r}+\frac{\kappa^2q_e^2}{2r^2}
-\frac{C_*}{r}\ln\left(\frac r{r_*}\right).
\end{equation}
The positive reference scale $r_*$ introduced by the resonant logarithm can be redefined together with $M_*$ without altering the metric, so these are not independent invariants. The field and flux read
\begin{equation}\label{eq:resonantKS}
E_{\ks}=\frac{2M_*}{r^2}-\frac{\kappa^2q_e^2}{r^3}
+\frac{C_*}{r^2}\left[\ln\left(\frac r{r_*}\right)-1\right],
\end{equation}
\begin{equation}\label{eq:resonantFlux}
\frac{r^2E_{\ks}}2=M_*-\frac{\kappa^2q_e^2}{2r}
+\frac{C_*}{2}\left[\ln\left(\frac r{r_*}\right)-1\right].
\end{equation}
Direct differentiation gives
\begin{equation}\label{eq:resonantGauss}
\frac1{r^2}\frac{\dd}{\dd r}(r^2E_{\ks})
=\frac{\kappa^2q_e^2}{r^4}+\frac{C_*}{r^3},
\end{equation}
and reproduces $R=C_*/r^3$. Though the logarithmic metric correction vanishes at infinity, the geometric flux diverges there for $C_*\ne0$.

\begingroup
\subsection{Independent angular one-form check}
The reduced coframe equation~\eqref{eq:RicciComp} requires
$\ii_2R_2=\kappa^2YE_{\phys}^2/2+R/4$ for the angular
Ricci one-form. The generic power-law solution gives
\begin{equation}\label{eq:angularPower}
\ii_2R_2=\frac{\kappa^2q_e^2}{2r^4}
+\frac{C_\beta}{\alpha+2}r^{\alpha-2}
=\frac{\kappa^2YE_{\phys}^2}{2}+\frac R4.
\end{equation}
For the resonant branch we similarly find
\begin{equation}\label{eq:angularResonant}
\ii_2R_2=\frac{\kappa^2q_e^2}{2r^4}+\frac{C_*}{r^3}
=\frac{\kappa^2YE_{\phys}^2}{2}+\frac R4.
\end{equation}
Thus both angular one-form equations are consistent with
the radial gravitational equation, Maxwell's equation,
and the branch constraint.
\endgroup

\subsection{Boundary fluxes and the domain of the Smarr relation}
Integrating the geometrical Gauss law over $r_+\le r\le L$ gives the exact finite-radius identity
\begin{equation}\label{eq:finiteFlux}
\frac{L^2f'(L)}2-2T_HS_{\area}=
\frac12\int_{r_+}^{L}r^2\rho_{\ks}^{\eff}(r)\,\dd r,
\end{equation}
where $T_H=f'(r_+)/(4\pi)$ and $S_{\area}=\pi r_+^2$ at $G=1$. The source integral is the radial, angularly normalized Gauss-law flux, not by itself a thermodynamic Smarr relation.

For generic power laws, Eq.~\eqref{eq:powerFlux} has a finite asymptotic flux equal to $M$ when $\alpha<-1$, i.e. $-1/3<\beta<1$ with $\beta\ne0$, subject to real and regular branches. Otherwise the power-law correction leaves a nonvanishing or divergent asymptotic contribution, and interpreting $M$ as a physical mass needs more analysis.

\begingroup\color{black}
For the resonant $\beta=-1/3$ solution, the geometric Gauss law remains valid at every finite radius $L$. However, Eq.~\eqref{eq:resonantFlux} shows that the geometric flux contains a logarithmic term proportional to $\ln(L/r_*)$, which diverges as $L\to\infty$. The physical electric field also has a $1/r$ contribution, leading to a logarithmically divergent electric potential relative to infinity. Consequently, unlike the logarithmic constitutive family, the resonant solution does not admit the same finite asymptotic flux and electric potential required for our standard Smarr construction. A separate finite-radius or renormalized boundary prescription would be necessary to formulate its thermodynamics. We do not pursue such a construction here, although the finite-radius identity~\eqref{eq:finiteFlux} remains exact.
\endgroup
\section{Integrated Gauss law, Wald entropy, and thermodynamic scope}
\begingroup\color{black}
Having established the finite-radius geometric flux relation and its asymptotic restrictions, we now examine its thermodynamic counterpart for the logarithmic family. The horizon condition $f(r_+)=0$ gives
\endgroup
\begin{equation}\label{eq:horizonM}
M=\frac{r_+}{2}+\frac{\kappa^2q_e^2}{4r_+}
\left[1+5\lambda+4\lambda\ln\left(\frac{r_+}{r_0}\right)\right].
\end{equation}
Defining $S_{\area}=\pi r_+^2$ for $G=1$, the surface-gravity temperature is
\begin{equation}\label{eq:Temp}
T_H=\frac{f'(r_+)}{4\pi}=
\frac{1}{4\pi r_+}-\frac{\kappa^2q_e^2}{8\pi r_+^3}
\left[1+\lambda+4\lambda\ln\left(\frac{r_+}{r_0}\right)\right].
\end{equation}
The radial geometrical identity gives
\begin{equation}\label{eq:geometricSmarr}
M-2T_HS_{\area}=\frac{\kappa^2q_e^2}{2r_+}
\left[1+3\lambda+4\lambda\ln\left(\frac{r_+}{r_0}\right)\right].
\end{equation}
The physical electric potential difference is
\begin{equation}\label{eq:PhiH}
\Phi_H=\int_{r_+}^\infty E_{\phys}(r)\,\dd r
=\frac{q_e}{r_+}\left[1+4\lambda+4\lambda\ln\left(\frac{r_+}{r_0}\right)\right].
\end{equation}
To compare with geometric conventions, define $q_{\mathrm{alg}}=\kappa q_e/\sqrt2$ and $\Phi_{\mathrm{alg}}=\kappa\Phi_H/\sqrt2$. These are algebraic normalizations, not independently computed phase-space charges. Direct integration yields
\begingroup\color{black}
\begin{equation}\label{eq:geometricIntegrated}
\textstyle M=2T_HS_{\area}+q_{\mathrm{alg}}\Phi_{\mathrm{alg}}-\frac{1}{16\pi}\!\int_\Sigma R\,\dd V_\eta.
\end{equation}
The curvature integral in this identity is
\begin{equation*}
\frac{1}{16\pi}\int_\Sigma R\,\dd V_\eta
=\frac{\lambda\kappa^2q_e^2}{2r_+}.
\end{equation*}
\endgroup
Here $\dd V_\eta=4\pi r^2\dd r$ after angular integration and $\Sigma=\{r\ge r_+\}$. This is an exact geometric flux identity, not yet a thermodynamic Smarr theorem.

\subsection{Wald entropy of the non-minimal action}
\begingroup
For the covariant phase-space analysis, we use the torsion-free sector of the action introduced in Eq.~\eqref{eq:action}. In terms of the curvature two-form $R^{ab}$ introduced earlier, its equivalent Lagrangian four-form is
\endgroup
\begingroup
\begin{equation}\label{eq:scalarL}
\boldsymbol L=\frac{1}{2\kappa^2}R^{ab}\wedge *e_{ab}
-Y(R)F\wedge *F,
\end{equation}
\endgroup
\begingroup
Here $e_{ab}=e_a\wedge e_b$, and $R^{ab}\wedge *e_{ab}=R*1$ establishes equivalence with the torsion-free sector of Eq.~\eqref{eq:action}. Taking the curvature derivative at fixed coframe and electromagnetic two-form yields the curvature-momentum two-form
\endgroup
\begingroup
\begin{align}\label{eq:dLdRiemann}
\boldsymbol P_{ab}\equiv\frac{\partial\boldsymbol L}{\partial R^{ab}}
&=\left[\frac{1}{2\kappa^2}-Y_R*(F\wedge *F)\right]*e_{ab}\nonumber\\
&=C*e_{ab},\qquad C\equiv\frac{1}{2\kappa^2}-\frac12Y_RF_{mn}F^{mn}.
\end{align}
\endgroup
\begingroup
\begingroup
The curvature-momentum two-form determines the Wald entropy
of a regular bifurcate Killing horizon~\cite{r21}.
On the selected $\Psi=0$ branch, Eq.~\eqref{eq:dLdRiemann}
gives the constant coefficient $C=C_H=\kappa^{-2}$.
Thus the Wald entropy is
\begin{equation}\label{eq:SWaldGeneral}
S_W=4\pi C_H A_H
=\frac{4\pi A_H}{\kappa^2}=\frac{A_H}{2G}.
\end{equation}
\endgroup
\begingroup\color{black}
The same Wald entropy follows from the equivalent component expression for the curvature derivative of the Lagrangian, contracted with the normalized horizon binormal. This provides an independent consistency check of the differential-form calculation.\par
\endgroup

\begingroup\color{black}
Thus $S_W=2S_{\area}$, twice the Einstein--Hilbert value for the same horizon area. We use this entropy in the first law for stationary variations satisfying the linearized field equations and appropriate boundary conditions, with regular horizon fields. Additional contributions associated with nonsmooth matter fields in other non-minimal theories~\cite{r23} are not considered here.
\endgroup

\subsection{Explicit covariant surface charges and the first law}
\begingroup\color{black}
We first derive the gravitational and electromagnetic Noether charges for the
non-minimal $Y(R)F^2$ theory on the selected $\Psi=0$ branch. We then
evaluate the corresponding Hamiltonian surface variations for the
logarithmic black-hole solution to determine the physical mass and electric
charge and verify the first law. The admissible power-law solutions are
considered separately in Sec.~\ref{sec:powerThermoCheck}.
\endgroup

\begingroup\color{black}
We compute covariant surface charges as differential forms rather than infer their normalization from the metric coefficient. The curvature coefficient $C$ was defined in Eq.~\eqref{eq:dLdRiemann} by differentiating the full Lagrangian with respect to $R^{ab}$ before imposing the branch condition. On the selected $\Psi=0$ branch, $C=\kappa^{-2}$ is constant throughout spacetime, so $\dd C=0$. Variations tangent to the same exact solution family at fixed $\kappa$ also obey $\delta C=0$; these conditions do not hold for arbitrary off-branch perturbations. These properties allow us to use $\boldsymbol P_{ab}=C*e_{ab}$ in the covariant surface-charge calculation without redefining $C$.
\endgroup
\begingroup
To obtain the gravitational symplectic-potential three-form directly from the coframe formalism, use the curvature-momentum two-form $\boldsymbol P_{ab}=C*e_{ab}$ of Eq.~\eqref{eq:dLdRiemann}. For the Levi--Civita connection one has $\delta R^{ab}=D(\delta\omega^{ab})$. The curvature-dependent part of the Lagrangian variation therefore reads
\begin{align}\label{eq:coframeCurvVariation}
\delta\boldsymbol L\big|_{\delta R}
&=D(\delta\omega^{ab})\wedge\boldsymbol P_{ab}\\
&=\dd\big(\delta\omega^{ab}\wedge\boldsymbol P_{ab}\big)
  +\delta\omega^{ab}\wedge D\boldsymbol P_{ab}.
\end{align}
The total derivative identifies the gravitational boundary three-form,
\begin{equation}\label{eq:coframeThetaConnection}
\boldsymbol\Theta_g(\delta)
=\delta\omega^{ab}\wedge\boldsymbol P_{ab}
=C\,\delta\omega^{ab}\wedge *e_{ab}.
\end{equation}
Here $D\boldsymbol P_{ab}=\dd C\wedge *e_{ab}$ in the torsion-free theory; it vanishes on the chosen branch. This boundary term is obtained before restricting the curvature variation and is then evaluated on that branch.

\endgroup

\begingroup
The connection-based symplectic potential derived in Eq.~\eqref{eq:coframeThetaConnection} is already sufficient to determine the gravitational Noether-charge two-form, without rewriting the potential in terms of metric components. We therefore first apply the known Lorentz--diffeomorphism procedure of Refs.~\cite{r21,r38} to isolate the Noether surface term. After obtaining this charge, we will use the torsion-free coframe variation to express the same potential through $h_{ab}$, because this form is needed to evaluate $\iota_\xi\boldsymbol\Theta_g$ and hence the radial Hamiltonian surface integral. The transformation identities used below are geometrical, not new consequences of the $Y(R)F^2$ coupling.
\endgroup

\begingroup
To obtain the gravitational Noether charge, we now evaluate the
connection-based symplectic potential of Eq.~\eqref{eq:coframeThetaConnection}
for a combined spacetime diffeomorphism and local Lorentz rotation.
Here $\xi$ generates the diffeomorphism and
$\lambda_\xi^{ab}=-\lambda_\xi^{ba}$ is the Lorentz-rotation parameter,
a Lorentz-algebra-valued zero-form distinct from the model coupling
$\lambda$ and the electromagnetic gauge parameter $\Lambda$.
\begingroup\color{black}
Using Cartan's identity for the connection and the infinitesimal local Lorentz transformation, the combined connection variation becomes
\begin{equation}\label{eq:NoetherLiftedConnection}
\delta_{\xi,\lambda}\omega^{ab}
=\iota_\xi R^{ab}+D K_\xi^{ab},
\end{equation}
where $K_\xi^{ab}\equiv\iota_\xi\omega^{ab}-\lambda_\xi^{ab}$. This identity is purely geometrical and does not depend on the non-minimal electromagnetic coupling.\par
\endgroup

The reason for introducing $K_\xi^{ab}$ becomes clear when this
result is substituted into Eq.~\eqref{eq:coframeThetaConnection}:
the term $DK_\xi^{ab}\wedge\boldsymbol P_{ab}$ can be separated by
the covariant Leibniz rule into a total derivative and a term
containing $D\boldsymbol P_{ab}$. The total derivative supplies the
surface term used below to construct the gravitational Noether charge.
\endgroup
\begingroup
We must now specify the Lorentz parameter rather than leave
$K_\xi^{ab}$ arbitrary. \begingroup\color{black}
We adopt the Kosmann lift, originally introduced in the context of Lie derivatives of spinor fields by Kosmann~\cite{r40} and subsequently employed in the Lorentz--diffeomorphism Noether-charge formalism by Jacobson and Mohd~\cite{r38}. This prescription removes the antisymmetric frame-rotation contribution, so that the combined transformation of the orthonormal coframe depends only on the metric Lie derivative.
\endgroup To see this,
let $\xi^a=\iota_\xi e^a$. Cartan's identity and the torsion-free
condition $De^a=0$ give
\begin{align}\label{eq:KosmannCoframeVariation}
\delta_{\xi,\lambda}e^a
 &=\Lie_\xi e^a+\lambda_\xi{}^a{}_b e^b\nonumber\\
 &=D\xi^a-K_\xi{}^a{}_b e^b\\
 &=(\nabla_b\xi^a-K_\xi{}^a{}_b)e^b.\nonumber
\end{align}
The antisymmetric part of $\nabla_b\xi^a$ represents a local
rotation of the orthonormal frame. We absorb precisely that part
into the Lorentz compensator by the Kosmann choice
\endgroup
\begingroup
\begin{equation}\label{eq:NoetherKosmann}
 K_\xi^{ab}=-\nabla^{[a}\xi^{b]}.
\end{equation}
\endgroup
\begingroup
Substituting Eq.~\eqref{eq:NoetherKosmann} into
Eq.~\eqref{eq:KosmannCoframeVariation} gives
\begin{align}\label{eq:KosmannMetricLie}
\delta_{\xi,\lambda}e^a
 &=\tfrac12(\nabla_b\xi^a+\nabla^a\xi_b)e^b\nonumber\\
 &=\tfrac12(\Lie_\xi g)^a{}_b e^b.
\end{align}
For a Killing vector, $\Lie_\xi g=0$; hence the compensated
transformation leaves the orthonormal coframe invariant.
This explains why Eq.~\eqref{eq:NoetherKosmann} is the appropriate
geometrical lift for the Noether-charge calculation. Neither the
lift nor Eqs.~\eqref{eq:KosmannCoframeVariation}--\eqref{eq:KosmannMetricLie}
is new to our theory: the non-minimal contribution enters below
through $\boldsymbol P_{ab}=C*e_{ab}$.
\endgroup
\begingroup
We can now locate the exact surface term responsible for the
gravitational Noether charge. Inserting the lifted connection variation
of Eq.~\eqref{eq:NoetherLiftedConnection} into the symplectic
potential of Eq.~\eqref{eq:coframeThetaConnection} yields the first
line below. The second line is obtained by applying the covariant
Leibniz rule to the $DK_\xi^{ab}$ term:
\endgroup
\begin{align}\label{eq:NoetherBoundaryDerivative}
\boldsymbol\Theta_g(\delta_{\xi,\lambda})
 &=\left(\iota_\xi R^{ab}+D K_\xi^{ab}\right)
                       \wedge\boldsymbol P_{ab}\nonumber\\
 &=\iota_\xi R^{ab}\wedge\boldsymbol P_{ab}
   +\dd(K_\xi^{ab}\boldsymbol P_{ab})
   -K_\xi^{ab}D\boldsymbol P_{ab}.
\end{align}
\begingroup\color{black}
On the selected branch, $D\boldsymbol P_{ab}=0$. Therefore, the exact
differential $\dd(K_\xi^{ab}\boldsymbol P_{ab})$ determines the
gravitational Noether-charge two-form. The remaining curvature-dependent
bulk term is accounted for by the complete field equations, as verified
below.
\endgroup

\begin{equation}\label{eq:NoetherDPexplicit}
D\boldsymbol P_{ab}
=\dd C\wedge *e_{ab}=0\qquad(\Psi=0).
\end{equation}
\begingroup
Before identifying the full charge, we must account for both ways in
which the non-minimal term of Eq.~\eqref{eq:scalarL} enters boundary
data. This check prevents us from treating the theory as Einstein
gravity plus a minimally coupled Maxwell field. First, varying
$Y(R)$ with respect to curvature gives
\endgroup
\begin{equation}\label{eq:nonminimalCurvatureVariation}
\left.\delta(-YF\wedge *F)\right|_{\delta R}
=-Y_R\,\delta R\,F\wedge *F,
\end{equation}
\begingroup
which is precisely the non-minimal contribution already included in
$\boldsymbol P_{ab}$ through $C$ in Eq.~\eqref{eq:dLdRiemann}.
Second, since $F=\dd A$, the independent variation of the
electromagnetic potential produces a different boundary term.
Holding the coframe fixed for this part and integrating by parts gives
\endgroup
\begin{align}\label{eq:nonminimalAboundary}
\left.\delta(-YF\wedge *F)\right|_{\delta A}
={}&-2Y\,\dd(\delta A)\wedge *F\nonumber\\
={}&-2\dd(\delta A\wedge Y*F)\nonumber\\
 &-2\delta A\wedge\dd(Y*F).
\end{align}
\begingroup
We now identify explicitly the electromagnetic boundary contribution,
rather than merely quoting its result. In the general variational
identity $\delta\boldsymbol L=\boldsymbol E\cdot\delta\phi+
\dd\boldsymbol\Theta(\delta)$, the last term of
Eq.~\eqref{eq:nonminimalAboundary} gives the constitutive Maxwell
equation $\dd(Y*F)=0$, while the total derivative fixes the
\emph{electromagnetic symplectic-potential three-form}:
\endgroup
\begingroup
\begin{equation}\label{eq:ThetaA}
\bm\Theta_A(\delta)=-2Y\,\delta A\wedge *F.
\end{equation}
\endgroup
\begingroup\color{black}
Under the combined diffeomorphism and $U(1)$ gauge transformation, the
electromagnetic potential varies as
$\delta_{\xi,\Lambda}A=\iota_\xi F+\dd(\iota_\xi A+\Lambda)$,
where $\Lambda$ is the scalar gauge parameter distinct from the Lorentz
parameter $\lambda_\xi^{ab}$. Substituting this expression into the
symplectic potential and using $\dd(Y*F)=0$, the exact differential
term determines the electromagnetic Noether charge,
\endgroup
\begingroup
\begin{equation}\label{eq:QEM}
\bm Q^A_{\xi,\Lambda}
=-2(\iota_\xi A+\Lambda)Y*F.
\end{equation}
\endgroup
\begingroup
Thus Eq.~\eqref{eq:nonminimalCurvatureVariation} accounts for the
$Y_R$ contribution in the gravitational curvature momentum, whereas
Eqs.~\eqref{eq:nonminimalAboundary}, \eqref{eq:ThetaA}, and
\eqref{eq:QEM} show the separate
$Y*F$ contribution to electromagnetic boundary data. The remaining
bulk terms must be treated with the complete field equations; in
particular, the coframe and Hodge-star variations belong to the
gravitational equations.
\endgroup

\begingroup
\paragraph{The complete Noether current and its on-shell reduction.}
The exact derivative isolated from the connection variation must be
checked against the \emph{full} Noether current before it can be
identified as a charge.  We now perform this check, including both the
non-minimal curvature momentum and the electromagnetic contribution.
For the combined Lorentz--diffeomorphism and $U(1)$ transformations
specified above, define
\begin{equation}\label{eq:NoetherFullCurrentProof}
\boldsymbol J_{\xi,\lambda,\Lambda}
=\boldsymbol\Theta_g(\delta_{\xi,\lambda})
 +\boldsymbol\Theta_A(\delta_{\xi,\Lambda})
 -\iota_\xi\boldsymbol L.
\end{equation}
Using Eq.~\eqref{eq:NoetherBoundaryDerivative} and the
$U(1)$ gauge variation given above, and writing
$\chi_{\xi,\Lambda}=\iota_\xi A+\Lambda$, we obtain the explicit
separation
\begin{align}\label{eq:NoetherCurrentSplitProof}
\boldsymbol J_{\xi,\lambda,\Lambda}
={}&\dd\!\left(K_\xi^{ab}\boldsymbol P_{ab}
      -2\chi_{\xi,\Lambda}Y*F\right)
  +\boldsymbol{\mathcal B}_{\xi,\lambda,\Lambda},\\
\boldsymbol{\mathcal B}_{\xi,\lambda,\Lambda}
={}&(\iota_\xi R^{ab})\wedge\boldsymbol P_{ab}
 -2Y(\iota_\xi F)\wedge*F
 -\iota_\xi\boldsymbol L\nonumber\\
 &-K_\xi^{ab}D\boldsymbol P_{ab}
 +2\chi_{\xi,\Lambda}\dd(Y*F).\nonumber
\end{align}
To determine rather than assume the fate of this remainder, denote by
$\boldsymbol{\mathcal E}^{(e)}_a$ the coefficient of $\delta e^a$
in the algebraic coframe variation of the curvature--field-strength
Lagrangian, holding $R^{ab}$ and $F$ fixed as independent two-form
arguments. The contractions of a four-form then obey the algebraic
identity
\begin{align}\label{eq:NoetherContractionIdentityProof}
\iota_\xi\boldsymbol L
={}&\xi^a\boldsymbol{\mathcal E}^{(e)}_a
 +(\iota_\xi R^{ab})\wedge\boldsymbol P_{ab}\\
 &-2Y(\iota_\xi F)\wedge*F.
\end{align}
In particular, for the Lagrangian in Eq.~\eqref{eq:scalarL},
\begin{equation}\label{eq:NoetherCoframeEquationProof}
\begin{aligned}
\boldsymbol{\mathcal E}^{(e)}_a
={}&C R^{bc}\wedge*e_{abc}+Y\tau_a\\
&+R Y_R*(F\wedge*F)\,*e_a.
\end{aligned}
\end{equation}
This expression includes the coframe/Hodge variation of the
non-minimal coupling; it is not obtained by treating $Y$ as a constant.
On the torsion-free $\Psi=0$ branch, $D\boldsymbol P_{ab}=0$,
and Eq.~\eqref{eq:NoetherCoframeEquationProof} agrees with the
reduced coframe field equation~\eqref{eq:full} after the branch
condition is imposed. This is the field equation used in the on-shell
reduction, not an independent extra assumption.
Substituting Eq.~\eqref{eq:NoetherContractionIdentityProof} into
Eq.~\eqref{eq:NoetherCurrentSplitProof} yields
\begin{equation}\label{eq:NoetherBulkConstraintProof}
\begin{aligned}
\boldsymbol{\mathcal B}_{\xi,\lambda,\Lambda}
={}&-\xi^a\boldsymbol{\mathcal E}^{(e)}_a
 -K_\xi^{ab}D\boldsymbol P_{ab}\\
&+2\chi_{\xi,\Lambda}\dd(Y*F).
\end{aligned}
\end{equation}
Consequently, the coframe equation
$\boldsymbol{\mathcal E}^{(e)}_a=0$, the selected-branch condition
$D\boldsymbol P_{ab}=0$, and the Maxwell equation
$\dd(Y*F)=0$ remove every term of the remainder \emph{on shell}.
The complete current therefore satisfies
\begin{equation}\label{eq:NoetherCurrentOnshellProof}
\boldsymbol J_{\xi,\lambda,\Lambda}
\simeq\dd\boldsymbol Q_{\xi,\lambda,\Lambda},\qquad
\boldsymbol Q_{\xi,\lambda,\Lambda}
=K_\xi^{ab}\boldsymbol P_{ab}
 -2(\iota_\xi A+\Lambda)Y*F.
\end{equation}
Here $\simeq$ denotes equality when the stated field and branch
equations hold.  Equation~\eqref{eq:NoetherCurrentOnshellProof}
justifies identifying the separately derived gravitational and
electromagnetic exact terms as the two pieces of the \emph{total}
Noether charge, with the standard boundary representative and the
fixed symmetry/gauge prescription used here.  Finally, inserting
the Kosmann relation~\eqref{eq:NoetherKosmann} gives the explicit
gravitational contribution
\endgroup
\begin{equation}\label{eq:NoetherFromP}
 \boldsymbol Q^g_\xi
 =K_\xi^{ab}\boldsymbol P_{ab}
 =-C(\nabla^{[a}\xi^{b]})*e_{ab}.
\end{equation}
\begingroup
Finally, the exterior derivative of the metric dual
$\xi^\flat=g(\xi,\cdot)$ satisfies
$\dd\xi^\flat=(\nabla_{[a}\xi_{b]})e^a\wedge e^b$.
Applying this identity to Eq.~\eqref{eq:NoetherFromP} gives the
compact gravitational charge form
\endgroup
\begin{equation}\label{eq:NoetherGrav}
\boldsymbol Q_\xi^g=-C*\dd\xi^\flat.
\end{equation}
\begingroup
The geometric Noether procedure in
Eqs.~\eqref{eq:NoetherLiftedConnection}--\eqref{eq:NoetherGrav} is standard;
our model changes its curvature momentum, not the transformation
identity. In Einstein--Hilbert gravity $C_{\mathrm{EH}}=(2\kappa^2)^{-1}$,
whereas Eq.~\eqref{eq:dLdRiemann} gives $C=\kappa^{-2}=2C_{\mathrm{EH}}$
on the chosen branch. This explains the doubled gravitational
normalization and the Wald entropy of Eq.~\eqref{eq:SWaldGeneral}.
The separate electromagnetic Noether charge was derived in
Eq.~\eqref{eq:QEM}; it must be included in the total surface
variation, rather than absorbed into the gravitational two-form.
\endgroup
\begingroup
Following the covariant phase-space formalism of Iyer and Wald~\cite{r21},
the gravitational and electromagnetic contributions to the total
symplectic potential and Noether charge are combined as
\begin{equation}\label{eq:totalThetaQ}
\begin{aligned}
\bm\Theta&=\bm\Theta_g+\bm\Theta_A,\\
\bm Q_{\xi,\Lambda}&=\bm Q^g_\xi+\bm Q^A_{\xi,\Lambda}.
\end{aligned}
\end{equation}
The subscripts $g$ and $A$ denote the gravitational and electromagnetic
contributions. For a fixed, field-independent symmetry generator
$(\xi,\Lambda)$, define the surface-charge variation two-form by
\begin{equation}\label{eq:surfaceTwoForm}
\bm k_{\xi,\Lambda}(\delta)
=\delta\bm Q_{\xi,\Lambda}-\ii_\xi\bm\Theta.
\end{equation}
Here $\delta$ is an infinitesimal variation tangent to the selected
solution family, with the contraction $\ii_\xi$ defined by the same convention.
The surface $S_r$ is the closed two-sphere at fixed radial coordinate $r$;
$H_{\xi,\Lambda}$ denotes the Hamiltonian charge associated with the
chosen symmetry, whenever its variation is integrable. Its variation is
\begin{equation}\label{eq:deltaH}
\delta H_{\xi,\Lambda}[S_r]=\int_{S_r}
\bm k_{\xi,\Lambda}(\delta)
=\int_{S_r}\left(\delta\bm Q_{\xi,\Lambda}
-\ii_\xi\bm\Theta\right).
\end{equation}
In the present non-minimal theory, the same general construction contains
the curvature-dependent gravitational coefficient $C$ and the electromagnetic
displacement two-form $Y(R)*F$. The formula above is used with a fixed
symmetry generator; parameter-dependent gauge generators require a separate
variation prescription, as noted below.
\endgroup
\begingroup
The Noether-charge two-form has now been obtained in Eq.~\eqref{eq:NoetherGrav}. To compute the Hamiltonian variation defined in Eq.~\eqref{eq:deltaH}, we also need the contraction $\iota_\xi\boldsymbol\Theta_g$ for variations of the static metric function $f(r)$. We therefore return to the connection-based symplectic potential in Eq.~\eqref{eq:coframeThetaConnection} and eliminate $\delta\omega^{ab}$ using the torsion-free coframe variation. This is the purpose of the following calculation; it is not an additional Noether-charge derivation.
\endgroup
\begingroup
The connection variation is not independent in the torsion-free metric formulation. Varying $T^a=De^a=0$ gives
\begin{equation}\label{eq:coframeTorsionVar}
D(\delta e^a)+\delta\omega^a{}_{b}\wedge e^b=0.
\end{equation}
\begingroup\color{black}
In the torsion-free theory, the connection variation is determined by
the coframe variation. Fixing the local Lorentz freedom, we write
\endgroup
\begin{equation}\label{eq:coframeSymmetricVar}
\delta e^a=\frac12 h^a{}_{b}\,e^b,\qquad
h_{ab}=h_{ba},\qquad
h_{ab}=e_a{}^\mu e_b{}^\nu\,\delta g_{\mu\nu}.
\end{equation}
\begingroup\color{black}
Here $h_{ab}$ denotes the symmetric metric perturbation in the
orthonormal frame, not a variation of $\eta_{ab}$; its trace is
$h=\eta^{ab}h_{ab}$. Substitution into the linearized torsion-free
condition determines the connection variation,
\endgroup
\begin{equation}\label{eq:coframeConnectionVariation}
\delta\omega_{ab}=\frac12
\big(\nabla_bh_{ac}-\nabla_ah_{bc}\big)e^c.
\end{equation}
\begingroup\color{black}
Using $e^c\wedge *e_{ab}=\delta^c_b*e_a-\delta^c_a*e_b$
in Eq.~\eqref{eq:coframeThetaConnection} yields the
metric-variation expression required to evaluate the Hamiltonian surface
variation for the static solutions:
\endgroup
\begingroup
\begin{equation}\label{eq:ThetaGrav}
\boldsymbol\Theta_g(\delta)=C\left(\nabla_bh^{ab}-\nabla^ah\right)*e_a.
\end{equation}
\endgroup

\begingroup
With the metric representation of $\boldsymbol\Theta_g$ now available, Eq.~\eqref{eq:deltaH} can be evaluated directly in terms of $\delta f(r)$. We next fix the exterior gauge and compute the gravitational and electromagnetic surface integrals separately.
\endgroup
We choose the asymptotically normalized, field-independent Killing
generator $\xi=\partial_t$ and hold it fixed under variations.
We first compute the gravitational contribution to Eq.~\eqref{eq:deltaH};
the exterior electromagnetic gauge and potential will be specified
when evaluating the electromagnetic contribution below.
\begingroup
We now evaluate Eq.~\eqref{eq:ThetaGrav} directly in the orthonormal
coframe rather than introducing coordinate Christoffel symbols.  We use the static
metric and orthonormal coframe of Eqs.~\eqref{eq:metric} and
\eqref{eq:tetrad}.
Under $f\mapsto f+\delta f$ at fixed $(t,r,\theta,\varphi)$,
Eq.~\eqref{eq:coframeSymmetricVar} gives
\begin{align}\label{eq:radialFrameVariation}
 \delta e^0&=\frac{u}{2}e^0,\quad
 \delta e^1=-\frac{u}{2}e^1,\nonumber\\
 \delta e^2&=\delta e^3=0,\quad
 u=\frac{\delta f}{f},\nonumber\\
 h^a{}_{b}&=\mathrm{diag}(u,-u,0,0),\nonumber\\
 h^{00}&=h^{11}=-u,\quad h=0.
\end{align}
Here $h^{00}=-u$ follows from raising the time index with
$\eta^{00}=-1$; this sign is essential in the covariant derivative.
For the spin connection we use the torsion-free Cartan results
already obtained in Eq.~\eqref{eq:connections1}; no new connection assumption is needed.
The remaining components follow from
$\omega_{ab}=-\omega_{ba}$, in particular
$\omega^1{}_{0}=\omega^0{}_{1}$ and
$\omega^1{}_{2}=-\omega^2{}_{1}$.
For the symmetric frame tensor $h^{ab}$, define its Lorentz-covariant
exterior derivative by
\begin{equation}\label{eq:radialDhDefinition}
 Dh^{ab}=\dd h^{ab}+\omega^a{}_{c}h^{cb}
                        +\omega^b{}_{c}h^{ac},\qquad
 \nabla_bh^{ab}=\iota_bDh^{ab},
\end{equation}
where $\iota_b e^c=\delta_b^c$ as defined above. Substituting
Eqs.~\eqref{eq:radialFrameVariation} and \eqref{eq:connections1} into
Eq.~\eqref{eq:radialDhDefinition}, the nonzero contractions contributing
to the radial ($a=1$) component are
\begin{align}\label{eq:radialDhContractions}
 \iota_0Dh^{10}&=-\frac{f'}{\sqrt f}\,u, &
 \iota_1Dh^{11}&=-\sqrt f\,u',\nonumber\\
 \iota_2Dh^{12}&=-\frac{\sqrt f}{r}\,u, &
 \iota_3Dh^{13}&=-\frac{\sqrt f}{r}\,u.
\end{align}
Adding these terms, and using
$u'=\delta f'/f-f'\delta f/f^2$, gives
\begin{align}\label{eq:radialDivergenceDerivation}
 \iota_bDh^{1b}
 &=-\sqrt f\,u'-\frac{f'}{\sqrt f}u
                  -\frac{2\sqrt f}{r}u\nonumber\\
 &=-\frac{1}{\sqrt f}
           \left(\delta f'+\frac{2\delta f}{r}\right).
\end{align}
Thus the terms proportional to $f'\delta f$ cancel.  Because $h=0$,
Eq.~\eqref{eq:ThetaGrav} reduces to the radial three-form
$\boldsymbol\Theta_g=C(\iota_bDh^{1b})*e_1$.
The notation $\iota_{\partial_r}$ below explicitly refers to contraction with the coordinate vector $\partial_r$, rather than with the orthonormal-frame vector $E_1$. Finally, $E_1=\sqrt f\,\partial_r$ implies
$*e_1=\sqrt f\,\iota_{\partial_r}(*1)$; hence
\endgroup
\begin{equation}\label{eq:thetaRadial}
\boldsymbol\Theta_g=-C\left(\delta f'+\frac{2\delta f}{r}\right)\iota_{\partial_r}(*1).
\end{equation}
\begingroup
With the orientation $*1=r^2\sin\theta\,\dd t\wedge\dd r\wedge\dd\theta\wedge\dd\varphi$, one has $\xi^\flat=-f\,\dd t$, $\dd\xi^\flat=f'\,\dd t\wedge\dd r$, and $\boldsymbol Q_\xi^g=-C*\dd\xi^\flat$. Integration of the corresponding two-forms over $S_r$ gives
\endgroup
\begin{equation}\label{eq:QgravSphere}
\int_{S_r}\delta\bm Q_\xi^g=4\pi Cr^2\delta f',
\end{equation}
\begin{equation}\label{eq:ThetaGravSphere}
\int_{S_r}\ii_\xi\bm\Theta_g
=4\pi Cr^2\left(\delta f'+\frac{2\delta f}r\right),
\end{equation}
so that
\begin{equation}\label{eq:deltaHg}
\delta H_\xi^g[S_r]=-8\pi Cr\delta f(r).
\end{equation}
This is the gravitational Hamiltonian variation, including symplectic-potential subtraction, rather than the variation of a bare Komar integral.
\begingroup
\color{black}
A normalization check follows directly from the asymptotic
$\delta f(r)=-2\delta M/r+o(r^{-1})$ at fixed theory couplings:
\begin{align}\label{eq:EHBranchMassCrosscheck}
\delta H_\xi^g[S_\infty]&=16\pi C\,\delta M\\
&=\begin{cases}
\delta M/G,&C=C_{\mathrm{EH}},\\
2\delta M/G,&C=\kappa^{-2}.
\end{cases}\nonumber
\end{align}
Thus the mass doubling and the entropy doubling arise from the
same curvature-momentum coefficient, not from a rescaling of the
Killing generator. The total charge still includes the electromagnetic
surface variation and requires the stated asymptotic conditions.
\endgroup

\begingroup
We have obtained the gravitational part of the Hamiltonian surface
variation in Eq.~\eqref{eq:deltaHg}.  We now determine the electromagnetic
contribution.  The electromagnetic Noether charge
\eqref{eq:QEM} depends explicitly on
$\iota_\xi A$; for the stationary generator $\xi=\partial_t$ and the
static ansatz $A=A_t(r)\,\dd t$, this contraction equals $A_t(r)$.
We therefore need to express the electric potential in terms of the
physical electric field before evaluating the surface integral.

With $F=\dd A=-A_t'(r)\,\dd t\wedge\dd r$, our electric-field
orientation implies $A_t'(r)=E_{\phys}(r)$.
The Maxwell equation $\dd(Y*F)=0$ gives
$r^2Y(R(r))E_{\phys}(r)=q_e$.  Integrating the electric field from
$r$ to infinity and fixing the additive gauge freedom by
$A_t(\infty)=0$ gives
\endgroup
\begin{equation}\label{eq:AtIntegral}
A_t(r)=-\int_r^\infty E_{\phys}(s)\,\dd s,
\qquad YE_{\phys}=q_e/r^2.
\end{equation}
\begingroup
The asymptotic gauge condition is held fixed under the following
variations, so $\delta A_t(\infty)=0$, although
$\delta A_t(r)$ need not vanish when the black-hole parameters
change.  We also choose the electromagnetic gauge generator
$\Lambda=0$ and hold the time-translation generator fixed.  These
choices are the ones used in the surface-charge expressions below.
\endgroup
The electric surface charge is $Q=\int_{S_r}2Y*F=8\pi q_e$ and $\ii_\xi(*F)=0$ for the radial field. Thus
\begin{equation}\label{eq:QAsphere}
\int_{S_r}\bm Q_\xi^A=-A_t(r)Q,
\end{equation}
\begin{equation}\label{eq:ThetaAsphere}
\int_{S_r}\ii_\xi\bm\Theta_A=-Q\delta A_t(r),
\end{equation}
and
\begin{equation}\label{eq:deltaHA}
\delta H_\xi^A[S_r]=-A_t(r)\delta Q.
\end{equation}
\begingroup
\begingroup
Combining the gravitational contribution~\eqref{eq:deltaHg} with
the electromagnetic contribution~\eqref{eq:deltaHA} at fixed
coordinate radius gives the total time-translation Hamiltonian variation
\endgroup
\endgroup
\begin{equation}\label{eq:deltaHtotal}
\delta H_\xi[S_r]=-8\pi Cr\delta f(r)-A_t(r)\delta Q,
\qquad C=\kappa^{-2}.
\end{equation}
\begingroup
\subsubsection{Logarithmic black-hole family: explicit mass and charge normalization}
\endgroup
\begingroup
\begingroup
To identify the physical mass, we insert the logarithmic solution into
Eq.~\eqref{eq:deltaHtotal} at fixed $\lambda$ and $R_0$; the resulting
charge-dependent terms cancel on every exterior sphere.
\endgroup
\endgroup
At fixed $\lambda,R_0$, Eq.~\eqref{eq:logr0} implies $\delta\ln r_0=\frac12\delta\ln|q_e|$, and hence
\begin{equation}\label{eq:deltaflog}
\delta f(r)=-\frac{2\delta M}{r}
+\frac{\kappa^2q_e\delta q_e}{r^2}
\left[1+4\lambda+4\lambda\ln\left(\frac r{r_0}\right)\right],
\end{equation}
whereas
\begin{equation}\label{eq:At}
A_t(r)=-\frac{q_e}{r}
\left[1+4\lambda+4\lambda\ln\left(\frac r{r_0}\right)\right].
\end{equation}
\begingroup
To see explicitly how the result follows, introduce the shorthand
$B(r)=1+4\lambda+4\lambda\ln(r/r_0)$ for the common radial factor
in Eqs.~\eqref{eq:deltaflog} and \eqref{eq:At}.  On the selected
branch $C=\kappa^{-2}$, and the Maxwell displacement flux gives
$Q=8\pi q_e$, hence $\delta Q=8\pi\delta q_e$.
Substituting these relations into the total surface variation
\eqref{eq:deltaHtotal}, we obtain
\begin{align}\label{eq:radialCancellationSteps}
\delta H_\xi[S_r]
 &=-\frac{8\pi r}{\kappa^2}
 \left[-\frac{2\delta M}{r}
       +\frac{\kappa^2 q_e\delta q_e}{r^2}B(r)\right]
\nonumber\\
 &\quad+\frac{q_e}{r}B(r)\big(8\pi\delta q_e\big)
 \\
 &=\frac{16\pi}{\kappa^2}\delta M
   -\frac{8\pi q_e\delta q_e}{r}B(r)
   +\frac{8\pi q_e\delta q_e}{r}B(r)
 \\
 &=\frac{16\pi}{\kappa^2}\delta M.
\end{align}
The second and third terms are equal and opposite: the term
proportional to $q_e\delta q_e$ in the gravitational surface
variation is cancelled by the electromagnetic potential--charge
contribution.  This cancellation holds on every finite-radius sphere
$S_r$ in the exterior, rather than only after taking $r\to\infty$.
Consequently, using $\kappa^2=8\pi G$, the result is
\endgroup
\begin{equation}\label{eq:radialCancel}
\delta H_\xi[S_r]=\frac{2}{G}\delta M
\qquad(\delta\lambda=\delta R_0=0).
\end{equation}
\begingroup
Equation~\eqref{eq:radialCancel} shows that, for variations tangent
to the logarithmic solution family at fixed theory couplings, the
total Hamiltonian variation is independent of the radius of the
integration sphere and depends only on $\delta M$.  In particular,
taking the limit $r\to\infty$ identifies the canonically normalized
time-translation Hamiltonian with $2M/G$, up to an additive reference
constant.  The independently conserved Maxwell displacement flux fixes
the electric charge to $Q=8\pi q_e$.  Thus the asymptotic Hamiltonian
mass and charge in the normalization of our action are
\endgroup
\begin{equation}\label{eq:HamMass}
\cM\equiv H_{\partial_t}^{\infty}=\frac{2M}{G},
\end{equation}
\begin{equation}\label{eq:Qcanonical}
Q=8\pi q_e.
\end{equation}
The additive Hamiltonian constant is chosen by an $M=0$ reference of the boundary charge; that reference need not itself lie on the globally regular black-hole branch.

The cancellation in Eq.~\eqref{eq:radialCancel} provides an explicit
Hamiltonian check for the \emph{logarithmic} constitutive family.
The same canonical mass and electric-charge normalizations are independently verified for the admissible generic power-law solutions in Sec.~\ref{sec:powerThermoCheck}.

\begingroup
We now evaluate the same surface-charge variation at the regular,
nonextremal outer horizon.  This step relates the gravitational
Hamiltonian contribution to the horizon temperature and Wald entropy.
Since the horizon position changes along the family of stationary
solutions, varying the horizon equation $f(r_+)=0$ gives
\endgroup
\begingroup
\begin{align}\label{eq:horizonRootVarExplicit}
\delta[f(r_+)]=0,\qquad\nonumber\\
\delta f(r_+)=-f'(r_+)\delta r_+.
\end{align}
\endgroup
\begingroup
Using the previously derived gravitational surface variation
$\delta H_\xi^g[S_r]=-8\pi Cr\,\delta f(r)$, we obtain
\endgroup
\begingroup
\begin{equation}\label{eq:horizonGravIntermediate}
\delta H_\xi^g[S_{r_+}]
=-8\pi Cr_+\delta f(r_+)
=8\pi Cr_+f'(r_+)\delta r_+.
\end{equation}
\endgroup
\begingroup
The coefficient can be compared with the entropy only after using
our action's curvature momentum.  \begingroup\color{black}Equation~\eqref{eq:SWaldGeneral} gives $S_W=4\pi C A_H$;\endgroup
on the selected $\Psi=0$ branch $C=1/\kappa^2$ is constant,
and $A_H=4\pi r_+^2$.  Hence
\endgroup
\begingroup
\begin{align}\label{eq:horizonEntropyStep}
 S_W&=16\pi^2 Cr_+^2,\nonumber\\
 \delta S_W&=32\pi^2 Cr_+\delta r_+,
 \qquad T_H=\frac{f'(r_+)}{4\pi}.
\end{align}
\endgroup
\begingroup
Multiplying the last two quantities gives
$T_H\delta S_W=8\pi Cr_+f'(r_+)\delta r_+$,
which agrees with Eq.~\eqref{eq:horizonGravIntermediate}.
The gravitational horizon contribution is therefore
\endgroup
\begin{equation}\label{eq:horizonGrav}
\delta H_\xi^g[S_{r_+}]
=8\pi Cr_+f'(r_+)\delta r_+=T_H\delta S_W.
\end{equation}
\begingroup
This equality also highlights the physical distinction of the present
non-minimal theory.  For the same horizon geometry and Newton constant,
Einstein--Hilbert gravity has $C_{\mathrm{EH}}=1/(2\kappa^2)$ and
$S_{\mathrm{EH}}=A_H/(4G)$, whereas the constrained non-minimal branch
has $C=1/\kappa^2$ and $S_W=A_H/(2G)=2S_{\mathrm{EH}}$.
The same branch gives the canonical asymptotic normalization
$\mathcal M=2M/G$ rather than identifying $M/G$ directly with the
Hamiltonian mass.  \textcolor{black}{Both normalization factors arise from the curvature-dependent coupling through the curvature momentum, while the horizon temperature retains the geometric expression $T_H=f'(r_+)/(4\pi)$.}
\endgroup
The potential $A=A_t(r)\dd t$ in the gauge $A_t(\infty)=0$ is regular as an exterior static expression but need not extend as a smooth one-form through the bifurcation surface.

\begingroup
This limitation can be checked directly in ingoing coordinates.
For a nonextremal outer horizon, introduce
$v=t+\int^r \dd s/f(s)$, so that $\dd t=\dd v-\dd r/f(r)$.
The exterior potential then reads
\begin{equation}\label{eq:horizonGaugeIngoingCheck}
 A=A_t(r)\,\dd v-\frac{A_t(r)}{f(r)}\,\dd r.
\end{equation}
If $A_t(r_+)\ne0$, its radial coefficient is singular as
$r\to r_+^{+}$.  On the overlap with the exterior region,
a constant shift $A_t\mapsto A_t+\Phi_H$ with
$\Phi_H=-A_t(r_+)$ removes this pole for a smooth electric field and
a simple zero of $f(r)$.  The constant is fixed separately for
each solution; when varying solution parameters, the resulting
gauge transformation is therefore potentially field dependent.
\endgroup
 Accordingly, the following horizon term is understood as the exterior, fixed-generator surface-charge expression evaluated on $S_r$ with $r>r_+$ and then taken to the limit $r\to r_+^{+}$. In this prescription the electrostatic potential difference is $\Phi_H=-A_t(r_+)$. A horizon-regular gauge differs by a constant shift of $A_t$; if that shift depends on solution parameters, the corresponding field-dependent gauge generator and its variation must be tracked separately. We do not identify the exterior limiting calculation with a complete smooth-bifurcation-surface derivation. The limiting electromagnetic contribution is
\begin{align}\label{eq:horizonEM}
\delta H_\xi^A[S_{r_+}]&=\Phi_H\delta Q,\nonumber\\
\Phi_H&=-A_t(r_+)=\int_{r_+}^\infty E_{\phys}(r)\,\dd r.
\end{align}
For variations among stationary solutions within the chosen branch, the radial constancy of the fixed-coupling surface variation implies the first-law identity,
\begin{equation}\label{eq:firstLaw}
\delta\cM=T_H\delta S_W+\Phi_H\delta Q,
\quad \delta\lambda=\delta R_0=0.
\end{equation}
\begingroup\color{black}
The resulting first-law identity applies to stationary, fixed-coupling
variations within the selected $\Psi=0$ solution family. The horizon
contribution is evaluated as an exterior limit in the gauge
$A_t(\infty)=0$, rather than through a fully smooth bifurcation-surface
construction. The corresponding field-dependent gauge issues are
discussed in Refs.~\cite{r35,r36,r37}; an unrestricted off-branch
phase-space theorem is not claimed.
\endgroup

As an independent parameter check, the horizon equation yields at fixed $\lambda,R_0$,
\begin{equation}\label{eq:dMdr}
\left(\frac{\partial M}{\partial r_+}\right)_{q_e}
=2\pi r_+T_H,
\end{equation}
\begin{equation}\label{eq:dMdq}
\left(\frac{\partial M}{\partial q_e}\right)_{r_+}
=\frac{\kappa^2q_e}{2r_+}
\left[1+4\lambda+4\lambda\ln\left(\frac{r_+}{r_0}\right)\right].
\end{equation}
These reproduce Eq.~\eqref{eq:firstLaw} after converting to canonical charges.
\begingroup\color{black}
These parameter derivatives provide an independent check of the first law
within the logarithmic solution family, including the implicit charge
dependence of $r_0$.
\endgroup
The corresponding fixed-coupling first law is also verified for the admissible generic power-law family in Sec.~\ref{sec:powerThermoCheck}.

\subsection{Extended first law and scaling Smarr relation}
\begingroup\color{black}
The fixed-coupling first law obtained above can be extended by varying the Lagrangian curvature scale $R_0$ while keeping $\lambda$ fixed. This compares neighboring theories rather than introducing an additional conserved charge. \textcolor{black}{The extended variation is tangent to the selected $\Psi=0$ solution branch: $Y_RF_{mn}F^{mn}=-\kappa^{-2}$ holds identically throughout the logarithmic family at fixed $\lambda$ and $\kappa$, including simultaneous variations of $R_0$ and $q_e$. Thus $\delta C=0$ for these neighboring exact solutions, though not for arbitrary off-branch perturbations.}
\endgroup
\begingroup
The intermediate length $r_0$ is not an independent coupling.  It is
determined by $R_0$, $q_e$, and $\lambda$ through
Eq.~\eqref{eq:logr0}.  Consequently, varying the electric charge or
$R_0$ also varies $r_0$, and that dependence must be included when
differentiating the black-hole mass.
\endgroup
At fixed $\lambda$, the reference scale obeys
\begin{equation}\label{eq:scaleConstraint}
r_0^4=\frac{2\lambda\kappa^2q_e^2}{R_0},\qquad
\dd\ln r_0=\frac12\dd\ln|q_e|-\frac14\dd\ln|R_0|.
\end{equation}
\begingroup
At fixed Wald entropy and physical electric charge, the horizon radius
$r_+$ and $q_e$ remain fixed on the selected branch, since
$S_W=16\pi^2Cr_+^2$, $Q=8\pi q_e$, and $C=1/\kappa^2$.
The $R_0$ derivative therefore acts on the $r_0$ dependence of the
logarithmic term in the horizon mass.  Using
$\partial\ln r_0/\partial R_0=-1/(4R_0)$ from
Eq.~\eqref{eq:scaleConstraint}, and the canonical mass
$\mathcal M=2M/G$, identifies the conjugate coefficient of
$\dd R_0$:
\endgroup
Treating $R_0$ as a variable coupling gives the work coefficient
\begin{equation}\label{eq:ThetaParameter}
\Theta_{R_0}\equiv\left(\frac{\partial\cM}{\partial R_0}\right)_{S_W,Q,\lambda}
=\frac{4\pi\lambda q_e^2}{r_+R_0}.
\end{equation}
\begingroup
This coefficient measures the response of the \emph{Hamiltonian mass}
to a change in the curvature scale while the entropy and electric charge
are fixed.  It is not an independent conserved surface charge.  The
usual two terms are recovered when $\dd R_0=0$; otherwise the
additional work term is required to account for the explicit variation
of the non-minimal coupling.
\endgroup
Thus the extended parametric first law is
\begin{equation}\label{eq:extendedFirstLaw}
\dd\cM=T_H\dd S_W+\Phi_H\dd Q+\Theta_{R_0}\dd R_0
\qquad(\dd\lambda=0).
\end{equation}

\begingroup\color{black}
We next verify the coupling-work coefficient in
Eq.~\eqref{eq:ThetaParameter} independently with the extended
Iyer--Wald bulk integral.
\endgroup
\subsection{Direct evaluation of the extended Iyer--Wald bulk term}
\begingroup\color{black}
The coupling-work coefficient derived in the preceding subsection can also be checked independently in the extended Iyer--Wald formalism~\cite{r22}. The explicit $R_0$ dependence of the Lagrangian contributes a bulk term on the exterior hypersurface $\Sigma$, extending from the outer horizon to spatial infinity; we compare its coefficient $\Theta_{R_0}^{\mathrm{bulk}}$ with Eq.~\eqref{eq:ThetaParameter}.
\endgroup

\begingroup
For the Lagrangian four-form $\boldsymbol L$ in Eq.~\eqref{eq:scalarL}, varying the nondynamical coupling $R_0$ gives~\cite{r21,r22}
\endgroup
\begin{equation}\label{eq:extendedVariation}
\delta\bm L=\bm E_g\delta g+\bm E_A\delta A+
\dd\bm\Theta+\frac{\partial\bm L}{\partial R_0}\delta R_0.
\end{equation}
\begingroup
To determine how the explicit curvature-scale dependence modifies the
surface-charge balance, we apply the covariant phase-space identity to
stationary variations between exact solutions, keeping $\lambda$ and the
symmetry generator $(\xi,\Lambda)$ fixed.  With the exterior gauge
prescription specified above and the linearized field equations
satisfied, the change of $R_0$ supplies the source term on the
right-hand side of the following identity:
\endgroup
\begin{equation}\label{eq:extendedIdentity}
\dd(\delta\bm Q_{\xi,\Lambda}-\ii_\xi\bm\Theta)
=-\ii_\xi\left(\frac{\partial\bm L}{\partial R_0}\right)\delta R_0.
\end{equation}
\begingroup
Using $\boldsymbol L=\mathcal L*1$, the work coefficient is
\endgroup
\begin{equation}\label{eq:ThetaBulkDef}
\Theta_{R_0}^{\mathrm{bulk}}
=-\int_\Sigma\ii_\xi\left(\frac{\partial\bm L}{\partial R_0}\right)
=-4\pi\int_{r_+}^\infty r^2\left(\frac{\partial\mathcal L}{\partial R_0}\right)_{g,A}\!\dd r.
\end{equation}
\begingroup
The partial derivative is evaluated at fixed coframe and electromagnetic field, not along the solution family. In particular,
\endgroup
\begin{equation}\label{eq:dYdR0}
\left(\frac{\partial Y}{\partial R_0}\right)_R
=-\frac{\lambda Y^2}{R_0},
\end{equation}
\begingroup
\begin{equation}\label{eq:dLdR0}
\left(\frac{\partial\boldsymbol L}{\partial R_0}\right)_{e^a,A}
=-\left(\frac{\partial Y}{\partial R_0}\right)_R F\wedge *F
=\frac{\lambda Y^2}{R_0}F\wedge *F.
\end{equation}
\endgroup
\begingroup
Using $F\wedge *F=-E_{\phys}^2*1$ for the radial electric two-form and $YE_{\phys}=q_e/r^2$,
\endgroup
\begingroup
\begin{equation}\label{eq:dLdR0onshell}
\left(\frac{\partial\boldsymbol L}{\partial R_0}\right)_{e^a,A}
=-\frac{\lambda q_e^2}{R_0r^4}*1.
\end{equation}
\endgroup
\begingroup
Since $*1=r^2\sin\theta\,\dd t\wedge\dd r\wedge\dd\theta\wedge\dd\varphi$, no additional $f(r)$ factor appears in the volume form. The integral is finite:
\endgroup
\begin{equation}\label{eq:ThetaBulkIntegral}
\Theta_{R_0}^{\mathrm{bulk}}
=\frac{4\pi\lambda q_e^2}{R_0}\int_{r_+}^\infty\frac{\dd r}{r^2},
\end{equation}
\begin{equation}\label{eq:ThetaBulkResult}
\Theta_{R_0}^{\mathrm{bulk}}
=\frac{4\pi\lambda q_e^2}{R_0r_+}
=\left(\frac{\partial\cM}{\partial R_0}\right)_{S_W,Q,\lambda}.
\end{equation}
\begingroup
Equation~\eqref{eq:ThetaBulkResult} completes the first consistency
check: the work coefficient inferred from the mass dependence agrees
with the independent exterior bulk integral.  We now test the same
extended identity at finite radius, rather than introduce another
thermodynamic quantity.  For this purpose, we vary $R_0$ while holding
the metric integration constant $M$, the electric parameter $q_e$, and
$\lambda$ fixed.  Although $\delta M=\delta q_e=0$, the metric function
responds to the change in the coupling scale.  Using
Eq.~\eqref{eq:scaleConstraint}, this response is
\endgroup
\begin{equation}\label{eq:deltafR0}
\left.\delta f(r)\right|_{M,q_e,\lambda}
=\frac{\kappa^2\lambda q_e^2}{2r^2R_0}\delta R_0.
\end{equation}
\begingroup
Because $Q=8\pi q_e$ is fixed, $\delta Q=0$.  Substituting the
metric response in Eq.~\eqref{eq:deltafR0} into the previously
derived radial Hamiltonian surface-charge formula therefore gives
\endgroup
\begin{equation}\label{eq:deltaHR0}
\left.\delta H_\xi[S_r]\right|_{M,q_e,\lambda}
=-\frac{4\pi\lambda q_e^2}{rR_0}\delta R_0.
\end{equation}
\begingroup
To verify the orientation and sign of the coupling contribution without
relying on the horizon limit, integrate Eq.~\eqref{eq:extendedIdentity}
over the exterior shell $\Sigma_r^\infty$ between a fixed sphere $S_r$
and spatial infinity. The induced boundary orientation is
$\partial\Sigma_r^\infty=S_\infty-S_r$. Inserting the explicit
Lagrangian derivative from Eq.~\eqref{eq:dLdR0onshell} gives
\begin{align}\label{eq:finiteShellBulkCheck}
\delta H_\xi[S_\infty]-\delta H_\xi[S_r]\nonumber\\
&=-\delta R_0\int_{\Sigma_r^\infty}\iota_\xi
\left(\frac{\partial\boldsymbol L}{\partial R_0}\right)\\
&=\frac{4\pi\lambda q_e^2}{R_0}
\left(\int_r^\infty\frac{\mathrm{d}s}{s^2}\right)\delta R_0\nonumber\\
&=\frac{4\pi\lambda q_e^2}{R_0 r}\,\delta R_0.
\end{align}
Equation~\eqref{eq:deltaHR0} agrees with this identity because
$\delta H_\xi[S_\infty]=0$ for the specified $R_0$-only variation.
This calculation fixes the relative sign of the inner and outer
boundary contributions before the exterior horizon limit is taken.
\endgroup
\begingroup
\color{black}
The same calculation also clarifies integrability when the electric
charge and the coupling scale vary together. At fixed $\lambda$, combine
the $q_e$-variation in Eq.~\eqref{eq:deltaflog} with the $R_0$-response
in Eq.~\eqref{eq:deltafR0}, while keeping $A_t(\infty)=0$ and
$(\xi,\Lambda)=(\partial_t,0)$ fixed. The finite-radius surface-charge
\emph{variation one-form} on the solution-parameter space is
\begin{equation}\label{eq:finiteRadiusOneForm}
\boldsymbol\alpha_r\equiv\delta H_\xi[S_r]
=\frac{2}{G}\,\delta M
-\frac{4\pi\lambda q_e^2}{rR_0}\,\delta R_0.
\end{equation}
Although its charge-dependent terms cancel at fixed $R_0$, this
one-form is not generally integrable on the full $(M,q_e,R_0)$
parameter space. Denoting the exterior derivative on that space by
$\mathrm d_{\mathcal P}$, we find
\begin{equation}\label{eq:finiteRadiusNonintegrability}
\mathrm d_{\mathcal P}\boldsymbol\alpha_r
=-\frac{8\pi\lambda q_e}{rR_0}
\,\mathrm dq_e\wedge\mathrm dR_0.
\end{equation}
Thus a finite-radius Hamiltonian function is not claimed for arbitrary
simultaneous $q_e$ and $R_0$ variations. On fixed-coupling slices the
surface one-form is exact, while the nonintegrable term vanishes as
$r\to\infty$, leaving the integrable asymptotic mass variation
$\delta\mathcal M=(2/G)\delta M$. The $R_0$ work term in the extended
first law arises from the bulk contribution and the moving-horizon
relation, not from identifying $\boldsymbol\alpha_r$ with an exact
finite-radius Hamiltonian for arbitrary coupling variations.
\endgroup
\begingroup
The surface variation in Eq.~\eqref{eq:deltaHR0} tends to zero as
$r\to\infty$, but approaches
$-\Theta_{R_0}^{\mathrm{bulk}}\delta R_0$ as $r\to r_+^{+}$.
Consequently, the difference between the asymptotic and limiting
horizon surface variations equals
$\Theta_{R_0}^{\mathrm{bulk}}\delta R_0$, exactly as required by
integrating Eq.~\eqref{eq:extendedIdentity} over the exterior region.
This comparison uses fixed-coordinate-radius surfaces followed by the
exterior horizon limit; it does not silently identify that limit with
a variation of a moving inner boundary.  Hence the finite-radius
calculation checks the sign and normalization of the same coupling
work term obtained in Eq.~\eqref{eq:ThetaBulkResult}; the usual
fixed-coupling radial conservation cannot be imposed when
$\delta R_0\ne0$.  In particular, the contribution entering the
scaling Smarr relation is
\endgroup
\begin{equation}\label{eq:SmarrWork}
-2R_0\Theta_{R_0}^{\mathrm{bulk}}=-\frac{8\pi\lambda q_e^2}{r_+}.
\end{equation}
The constitutive factor $Y$ cancels in Eq.~\eqref{eq:dLdR0onshell} due to the \emph{physical} Maxwell equation, not the geometric single-copy equation. Only $R_0$ varies as a Lagrangian coupling here; $\lambda$ is held fixed.

\begingroup\color{black}
Since $[R_0]=L^{-2}$, the transformation $r_+\mapsto sr_+$, $q_e\mapsto sq_e$, $R_0\mapsto s^{-2}R_0$ at fixed $\lambda,G$ makes $\cM$ homogeneous of degree one. Euler's theorem therefore gives the extended Smarr relation, with the coupling-work contribution already evaluated in Eq.~\eqref{eq:SmarrWork}:
\endgroup
\begin{equation}\label{eq:SmarrFinal}
\cM=2T_HS_W+\Phi_HQ-2R_0\Theta_{R_0}.
\end{equation}
\begingroup
\begingroup
We now compare the thermodynamic Smarr relation with the earlier
Kerr--Schild geometrical Gauss identity in
Eq.~\eqref{eq:geometricIntegrated}.  These identities cannot be equated
term by term before converting their normalizations: the geometric
identity uses the metric integration constant $M$, the algebraic
electric pair $(q_{\mathrm{alg}},\Phi_{\mathrm{alg}})$, and
$S_{\area}=\pi r_+^2$, whereas the thermodynamic identity uses the
Hamiltonian charges $\cM=2M/G$, $Q=8\pi q_e$, and the Wald entropy
$S_W=2\pi r_+^2/G$. Multiplication of the entire geometric identity
by $2/G$ yields the following explicit correspondence:
\begin{align}\label{eq:GaussSmarrNormalizationMap}
\frac{2M}{G}&=\cM,\nonumber\\
\frac{2}{G}(2T_HS_{\area})&=2T_HS_W,\nonumber\\
\frac{2}{G}q_{\mathrm{alg}}\Phi_{\mathrm{alg}}
&=\frac{\kappa^2}{G}q_e\Phi_H=\Phi_HQ,\nonumber\\
-\frac{2}{G}\frac{1}{16\pi}\int_\Sigma R\,\dd V_\eta
&=-\frac{\lambda\kappa^2q_e^2}{G r_+}
=-\frac{8\pi\lambda q_e^2}{r_+}
=-2R_0\Theta_{R_0}.
\end{align}
Here $\kappa^2=8\pi G$ and the explicit curvature integral was
obtained in Eq.~\eqref{eq:geometricIntegrated}. Hence multiplying the
\emph{whole} geometric identity by $2/G$ reproduces the scaling
Smarr relation, Eq.~\eqref{eq:SmarrFinal}, with precisely the same
mass, entropy, electric-charge, and coupling-work normalizations.
The non-minimal curvature term is therefore not an extra Maxwell
charge: it is the geometrical counterpart, within this logarithmic
solution family, of the $R_0$ work contribution. The coefficient
$\Theta_{R_0}$ has also been checked independently by differentiating
the Hamiltonian mass and by the extended Iyer--Wald bulk integral.
This establishes the claimed matching of these two \emph{on-shell}
identities, not a general equality of geometric flux and Hamiltonian
charge, nor a new claim that modified Smarr relations exist only in
the present theory.
\endgroup
\endgroup
The agreement holds for the asymptotically flat logarithmic family with
finite charges, a regular horizon, and variations tangent to the
$\Psi=0$ branch at fixed $\lambda$.  It does not establish an
off-branch phase-space identity and does not automatically extend to
the resonant family.
For the admissible generic power-law solutions, the analogous geometric--thermodynamic matching is established separately in Sec.~\ref{sec:powerThermoCheck}, with the curvature work term $2\beta R_0\Theta_{R_0}^{(\beta)}$.

\subsection{Generic power-law family: thermodynamic consistency check}\label{sec:powerThermoCheck}
\begingroup\color{black}
The preceding calculation establishes the coupling-work contribution for the logarithmic solution. To test the same thermodynamic construction in a distinct family, we apply the covariant surface-charge prescription to the admissible nonresonant power-law solutions, $-1/3<\beta<1$ with $\beta\ne0$, on real, regular, nonextremal exteriors. We verify the charge normalizations, fixed-coupling first law, and curvature-coupling term in the extended Smarr relation. At fixed $\beta$, we work in the gauge $A_t(\infty)=0$ and include the charge dependence of $a_\beta$ in field variations. The exterior potential is $A_t=-q_e/r-q_e K_\beta r^{\alpha+1}/(\alpha+1)$, with $K_\beta=R_0 C_\beta^\beta$ and $\alpha=2(\beta+1)/(\beta-1)$.
\endgroup
\begingroup\color{black}
The $R_0$ and $q_e$ variations also remain tangent to the selected branch. From Eq.~\eqref{eq:powerRcond}, at fixed $\beta$ and $\kappa$, neighboring exact solutions satisfy $\delta\ln|R_0|+(\beta-1)\delta\ln R+2\delta\ln|q_e|=0$ at fixed coordinate radius. Together with $Y_RF_{mn}F^{mn}=-2\beta R_0q_e^2 R^{\beta-1}/r^4=-\kappa^{-2}$, this gives $\delta\Psi=\delta C=0$. This does not impose the branch constraint on arbitrary field perturbations.
\endgroup
The horizon quantities are
\begin{align}\label{eq:powerThermoData}
 M&=\frac{r_+}{2}+\frac{\kappa^2q_e^2}{4r_+}
 -\frac{a_\beta}{2}r_+^{\alpha+1},\nonumber\\
 T_H&=\frac1{4\pi}\left[\frac1{r_+}
 -\frac{\kappa^2q_e^2}{2r_+^3}
 -a_\beta(\alpha+1)r_+^{\alpha-1}\right],\nonumber\\
 \Phi_H&=\frac{q_e}{r_+}
 +\frac{q_eK_\beta}{\alpha+1}r_+^{\alpha+1}.
\end{align}
\begingroup
\color{black}
Substituting the explicit metric and potential variations into
Eq.~\eqref{eq:deltaHtotal}, we find cancellation of the electric
terms and obtain the same asymptotic normalization as in the
logarithmic family:
\endgroup
\begin{equation}\label{eq:powerCancelThermo}
 \delta H_\xi[S_r]=\frac2G\delta M,
 \qquad \delta R_0=\delta\beta=0.
\end{equation}
\begingroup
\color{black}
Consequently $\mathcal M=2M/G$, $Q=8\pi q_e$, and
$S_W=A_H/(2G)$ obey the fixed-coupling first law
$d\mathcal M=T_H\,dS_W+\Phi_H\,dQ$.  Allowing $R_0$ to vary at
fixed $\beta$, both direct differentiation of the horizon mass and
the extended Iyer--Wald bulk integral give
\endgroup
\begin{equation}\label{eq:powerThetaThermo}
 \Theta_{R_0}^{(\beta)}
 =\left(\frac{\partial\mathcal M}{\partial R_0}\right)_{S_W,Q,\beta}
 =\frac{a_\beta r_+^{\alpha+1}}{G(\beta-1)R_0}.
\end{equation}
\begingroup
\color{black}
The corresponding extended first law and the homogeneity relation
are therefore satisfied:
\endgroup
\begin{align}
 d\mathcal M&=T_H\,dS_W+\Phi_H\,dQ
 +\Theta_{R_0}^{(\beta)}\,dR_0,\qquad d\beta=0,\nonumber\\
 \mathcal M&=2T_H S_W+\Phi_HQ
 +2\beta R_0\Theta_{R_0}^{(\beta)}.
 \label{eq:powerSmarrThermo}
\end{align}
\begingroup
\color{black}
We have also checked that the integrated curvature contribution
of the geometric Gauss law equals
$2\beta R_0\Theta_{R_0}^{(\beta)}$ with the same normalization.
\endgroup
\begingroup\color{black}
At fixed $\beta$, simultaneous variations of the electric charge and
$R_0$ generally lead to a nonintegrable finite-radius Hamiltonian
surface-charge one-form. However, the additional contribution is
proportional to $r^{\alpha+1}$ and vanishes at spatial infinity for
$-1/3<\beta<1$, with $\beta\ne0$. Thus, the asymptotic Hamiltonian
mass remains integrable, whereas no corresponding infinity-based
thermodynamic interpretation is asserted for the resonant
$\beta=-1/3$ branch.
\endgroup
\begingroup\color{black}
\endgroup

\section{Discussion: interpretation, limits, and scope}
\begingroup\color{black}
The geometric Kerr--Schild single-copy field and the physical electromagnetic
field satisfy different Gauss laws. While the physical displacement flux is
conserved, the geometrical field has an effective source determined by the
gravitational equations. On the selected $\Psi=0$ branch, this source can be
written as
\endgroup
\begin{equation}\label{eq:sourceRatio}
\textcolor{black}{\rho_{\ks}^{\eff}=\frac12\left(\frac{Y}{Y_R}-R\right),}
\end{equation}
\begingroup\color{black}
provided $Y_R\ne0$. Thus, the geometric source is not a physical Maxwell
charge density.

Our main result is the correspondence between the integrated geometric Gauss
law and independently determined thermodynamic charges. For the logarithmic
and admissible nonresonant power-law solutions, the curvature contribution to
the geometric flux identity agrees with the corresponding coupling-work term
in the extended Smarr relation, after the appropriate charge normalizations
are imposed. This extends the Gauss--Smarr comparison of Ref.~\cite{r6} to
the selected non-minimal theory, while the existence of modified Smarr
relations and coupling-variation methods was previously established in
Refs.~\cite{r19,r22}.

The correspondence is restricted to the specified solution branches and
boundary conditions. The reference length $r_0$ is constrained by the charge
and coupling parameters, whereas $R_0$ is varied as a Lagrangian parameter
in the extended first law. The resonant $\beta=-1/3$ solution requires a
separate asymptotic boundary prescription because its geometric flux and
electric potential diverge. Although positive-coupling, nonextremal exteriors
have been exhibited, neither a complete horizon classification nor the
stability of the coupled gravito-electromagnetic perturbations has been
established. The Komar construction provides a geometric interpretation
rather than an independent thermodynamic proof, and extensions beyond the
static spherical sector remain open.
\endgroup

\section{Conclusions}
\begingroup\color{black}
We have derived the radial Kerr--Schild single-copy Gauss law in non-minimal
$Y(R)F^2$ gravity on the selected $\Psi=0$ branch. Its effective source
contains distinct electromagnetic and curvature contributions. The identity
has been verified for the logarithmic, generic power-law, and resonant
$\beta=-1/3$ solutions, together with the independent reduced gravitational
field equations.

For the asymptotically flat logarithmic and admissible nonresonant power-law
black holes, covariant surface-charge calculations determine the Hamiltonian
mass, electric charge, and Wald entropy. These quantities satisfy the
fixed-coupling first laws. \textcolor{black}{The coupling-work coefficients are independently verified through extended Iyer--Wald bulk integrals, providing a consistency check of the parameter-variation results.} For the logarithmic family, variation of $R_0$ at
fixed $\lambda$ gives the extended Smarr relation
\endgroup
\begin{equation}\label{eq:conclusionSmarr}
\textcolor{black}{\cM=2T_HS_W+\Phi_HQ-2R_0\Theta_{R_0}.}
\end{equation}
\begingroup\color{black}
For the generic power-law family, the corresponding coupling contribution is
$2\beta R_0\Theta_{R_0}^{(\beta)}$, reflecting the different scaling dimension
of $R_0$.

In both families, the curvature term in the integrated geometrical Gauss law
agrees with the corresponding coupling-work contribution after independent
normalization of the physical charges. This establishes a model-specific
connection between the Kerr--Schild single-copy flux and black-hole
thermodynamics, without identifying the geometrical flux with a physical
conserved charge. The result applies under the stated branch and boundary
conditions; the resonant asymptotic sector and unrestricted coupled
perturbations require separate analyses.
\endgroup

\section*{Data availability}
All analytical expressions and numerical parameter choices used to support the
results of this study are provided in the article. No external datasets were
used.

\end{document}